\documentclass[manuscript,nonacm,screen]{acmart}
\setcopyright{none}
\AtBeginDocument{}
\usepackage{amsmath}
\usepackage{array}
\usepackage{booktabs}
\usepackage{graphicx}
\usepackage{tabularx}

\title{Beyond Agreement: Measuring Where AI Advice Moves Risky Decisions}
\author{Shikha Shrestha}
\affiliation{%
  \department{Department of Computer Science and Engineering}
  \institution{Washington University in St. Louis}
  \city{St. Louis}
  \state{Missouri}
  \country{United States}}
\email{dshrestha@wustl.edu}

\author{Yiran Liu}
\affiliation{%
  \department{McKelvey School of Engineering}
  \institution{Washington University in St. Louis}
  \city{St. Louis}
  \state{Missouri}
  \country{United States}}
\email{yiranl@wustl.edu}

\author{Yevgeniy Vorobeychik}
\affiliation{%
  \department{Department of Computer Science and Engineering}
  \institution{Washington University in St. Louis}
  \city{St. Louis}
  \state{Missouri}
  \country{United States}}
\email{yvorobeychik@wustl.edu}

\begin{document}
\begin{abstract}
AI reliance is commonly measured by agreement. In preference-sensitive decisions, however, agreement may reflect existing preferences and thus obscure whether advice shifts choices. We address this using influence profiles that distinguish the \emph{magnitude} of advice effects from their \emph{direction}, and use them to study the impact of the nature of a recommendation on human decisions in a risky choice setting.
Specifically, in a randomized experiment, 565 participants each made 12 incentivized choices between safer and riskier lotteries, without advice or with recommendations attributed to Standard AI, Rule-disclosed AI, a Human financial advisor, or a Random peer. We find that recommending the safer rather than riskier option increased safer choices by 17--21 percentage points under the AI and Human advisor framings, as compared to 4 under the peer framing. Additionally, while Rule-disclosed AI and the Human advisor had similar estimated effects, participants chose the safer option more often under Rule-disclosed AI. 

\end{abstract}

\ccsdesc[500]{Human-centered computing~Empirical studies in HCI}
\ccsdesc[300]{Computing methodologies~Cognitive science}

\keywords{human--AI decision making, advice taking, influence, preference-sensitive decisions, reliance, risky choice}

\maketitle
\section{Introduction}
\label{sec:intro}

Should you settle the case or go to trial? Choose the higher insurance deductible or the lower one? Many consequential decisions involve a tradeoff between a safer option and a riskier alternative that offers a higher average payoff. 
Decisions of this kind do not have a universal ``correct'' answer---the best option depends on an individual's risk preferences~\cite{elwyn2009dual,dohmen2011individual,frey2017risk}. We refer to such decisions as \emph{preference-sensitive}.
Moreover, decades of research on decision-making under risk show that people's valuation of risky prospects systematically departs from expected-value and standard expected-utility benchmarks. 
In particular, in gain-domain choices, people tend to favor safer prospects even when a riskier alternative offers a higher expected monetary payoff \cite{kahneman1979prospect,tversky1992cumulative}. 
As people increasingly use AI systems for practical guidance and decision support \cite{chatterji2025how}, a natural question is: to what extent, and in what way do AI recommendations of choices among risky prospects impact final human decisions?

A prominent line of research on human--AI decision-making studies a closely related question of \emph{AI reliance}, documenting the extent to which people tend to rely on AI, as well as whether they do so \emph{appropriately}, 
accepting correct advice and rejecting incorrect advice \cite{guo2024decision,bansal2021whole,schemmer2023appropriate,vasconcelos2023explanations}. 
However, in the case of risky choice where correctness is ill-defined, it is not clear how the substance of recommendation would impact reliance (i.e., the tendency to follow the recommendation)---if at all.
People may simply follow the AI recommendation at a fixed rate, whatever its substance; or they may entirely ignore it, following it only if it agrees with their underlying risk preferences.
Our first concrete question (RQ1) is thus: do people tend to follow AI recommendations among pairs of risky choices, and how much does the nature of the recommendation (safer vs.~riskier option) influence the tendency to follow it?
We also ask (RQ2) how these patterns differ when the same recommendations are attributed (a) to an AI system rather than to a professional human advisor or a peer, and (b) to an AI system that displays a rationale for each recommendation. Since the rationale in our design varies with the recommended option, the second comparison tests a specific interface package rather than isolating the effect of explanation.

Answering RQ1 and RQ2 requires measures that separate reliance from influence. Studies of advice taking typically measure how much a judgment shifts from an initial estimate toward the advisor's \cite{yaniv2004receiving,soll2009strategies}, and studies of AI reliance typically measure it as \emph{agreement}, the share of decisions that match the AI's recommendation, or as switching toward it \cite{yin2019accuracy,guo2024decision}. Two distinctions are important here. First, agreement with a particular recommendation does not show that it changed behavior. A person may follow a recommendation because it suggests the option they would have chosen anyway. Second, knowing how much choices change when the recommendation changes does not show where those choices fall relative to choices made without advice. The recommendation effect captures the former; comparison with an unaided baseline establishes the latter.

We therefore distinguish \emph{reliance}, which measures how often people follow recommendations, from \emph{influence}, which aims to capture how much recommendations change human choices compared to recommendation-free behavior. We propose the notion of an \emph{influence profile} to address both distinctions. Specifically, its \emph{magnitude}, which we call the \emph{recommendation effect}, describes \emph{how much} choices change when the recommendation changes. Its \emph{directional profile}, on the other hand, describes where the choices fall relative to those of a randomly assigned group that received no advice. Two sources can thus have similar recommendation effects while leaving choices in different places, one safer and the other riskier than unaided choice.

Our second question (RQ2) pertains to the line of research asking whether people respond differently if the advice is provided by algorithms or by humans. 
The results in this literature are somewhat mixed.
In some cases, subjects appear to prefer or be more swayed by algorithmic advice than human, while the reverse is observed in other cases,
with numerous factors implicated in the directional differences including
the task and its framing, whether the human subjects have observed the algorithm make mistakes, as well as their own expertise \cite{dietvorst2015algorithm,logg2019algorithm,castelo2019task,burton2020systematic,jussupow2020why}. Explanations can also increase acceptance of AI recommendations regardless of whether they are correct \cite{bansal2021whole}. However, this work typically compares sources by how much their advice is followed, rather than the direction of its influence. 
An exception involves studies of ethical decisions, which often randomize the direction of advice \cite{krugel2023moral,leib2024corrupted}, finding, for example, that advice promoting dishonesty often increases dishonest behavior while advice promoting honesty does not, whether the advisor is AI or a human~\cite{leib2024corrupted}.
We extend this line of work to incentivized risky choices by combining randomized recommendation direction, a no-advice baseline, and AI, human advisor, and peer conditions. This design tests whether conditions with similar recommendation effects nevertheless produce different final choice distributions.

We examine RQ1 and RQ2 in a randomized experiment in which 565 participants each made 12 incentivized choices between a safer option and a riskier lottery with a higher average monetary payoff. Participants in a \emph{No advice} group decided on their own. The others saw a recommendation for each choice, attributed to one of four sources: a standard AI system (\emph{Standard AI}), an AI system that disclosed the rule behind its recommendation (\emph{Rule-disclosed AI}), a professional financial advisor (\emph{Human advisor}), or a randomly selected prior participant (\emph{Random peer}). Each advised participant received six safer and six riskier recommendations, and two mirrored task versions reversed which lottery pair carried which recommendation, so the recommendations were the same for every source. Standard AI, Human advisor, and Random peer differed only in the source label, while Rule-disclosed AI also displayed a short rationale for each recommendation. The recommendation effect is identified by how choices change when the recommendation is reversed, and the directional profile by comparison with the No advice group.

Our first result is that the same recommendations changed choices far more when attributed to an AI system or a professional financial advisor than when attributed to another participant (recommendation effects of 16.7--21.0 versus 4.0 percentage points). The AI labels produced effects similar to the professional credential.

Our second result is that two sources with similar recommendation effects had different directional profiles. The estimated effect of Rule-disclosed AI was largest for its safer recommendations, and that of Human advisor for its riskier ones, so participants chose the safer option on 61\% of trials under Rule-disclosed AI but 51\% under Human advisor, compared with 58\% without advice. An evaluation based only on overall agreement would not reveal this difference in final choices. These results concern the specific conditions we tested (Section~\ref{sec:conditions}), not AI versus human advice in general.

Two further analyses show what common proxies miss. Rule-disclosed AI and Random peer had nearly identical \emph{content selectivity}, the odds of agreeing with safer rather than riskier recommendations, even though their recommendation effects were 21.0 and 4.0 percentage points. Loss aversion predicted which option participants chose but not how much recommendations moved them, and participants inferred nearly the same decision rules for Standard AI, Human advisor, and Random peer despite their different effects.

In summary, we make three contributions: 

\begin{enumerate}

\item \textbf{Influence profile as a way to evaluate the impact of recommendations on decisions with no objectively correct answer.} We propose the notion of \emph{influence profile} which leverages randomized recommendation and a no-advice baseline to measure both the magnitude and direction of influence of recommendations.
This enables us to determine the influence of the substance of recommendations on choices made by human subjects.

\item \textbf{Experimental evidence that 
the identity of \emph{who} recommends the riskier or safer option (AI, human expert, or a peer) impacts choice.}
In particular, we find that the same recommendation had considerably more influence on the final choice made by the human subjects when it was ascribed to either AI or a human financial advisor, than to a peer.
Moreover, the tested conditions can produce different choice distributions despite similar recommendation effects.

\item \textbf{Evidence that preferences and beliefs about an advisor do not recover behavioral influence.} People's own preferences, the recommendations they agree with, and their beliefs about the recommender do not reliably predict how recommendations influence their choices.

\end{enumerate}

\section{Related Work}
\label{sec:related}
\paragraph{Advice-taking and preference-sensitive decisions.}
Advice-taking is commonly studied through the judge-advisor paradigm, in which a person makes an initial judgment, sees an advisor's judgment, and may then revise their response \cite{sniezek1995cueing,harvey1997taking,bonaccio2006advice}. This work has developed measures such as weight of advice, which captures how much a judgment shifts toward the advisor's estimate \cite{harvey1997taking,yaniv2000advice,soll2009strategies}. It has also shown that people give less weight to advice than to their own judgment, but rely on advice more when the advisor is an expert or the task is hard \cite{gino2007effects,yaniv2004receiving,sniezek2001trust}. Such measures do not require a correct answer, since they only record how much a judgment shifts toward advice. A correct answer is needed only to judge whether that shift was an improvement. In the absence of one, following a recommendation cannot be interpreted as appropriate reliance, and the more useful question is which option advice makes people more likely to choose. Reliance and influence can still be measured, but neither shows decision quality, that is, whether the resulting choices are better for the individual. Decisions in which reasonable people can choose differently given the same information are known as preference-sensitive. The concept is well established in medicine, where preference-sensitive care depends on patients' values \cite{wennberg2007preference,elwyn2009dual}, and it also applies to financial decisions that depend on an investor's preferences and tolerance for risk \cite{dacunto2019promises}.
\paragraph{Interfaces that shape choices.}
Preferences in these settings are often formed while deciding rather than retrieved ready-made, so the way a choice is presented can change what a person wants \cite{slovic1995construction,lichtenstein2006construction,payne1993adaptive}. Systems that make recommendations can therefore shape the very preferences they are meant to serve. Recommender interfaces shift users' stated opinions \cite{cosley2003seeing}, displayed predictions anchor later ratings \cite{adomavicius2013anchoring}, aggregate social signals shift judgment \cite{muchnik2013social}, and clinicians' recommendations can pull patients away from the option they initially preferred \cite{mendel2012physicians}. This raises a question that accuracy-based evaluation cannot address, and that matters most for systems designed to persuade, namely whether an interface helps people act on their values or changes those values \cite{susser2019technology}. Our study does not answer this question directly. It shows whether recommendations shift choices compared with people who chose without advice, not whether anyone's underlying preferences changed. Knowing where advice moves choices is nevertheless a first step toward asking whether that movement serves the people being advised.
\paragraph{Eliciting risk preferences.}
Risk preferences can be measured and predict behavior, although they vary across individuals and domains \cite{dohmen2011individual,frey2017risk,weber2002domain}, and choices between monetary lotteries are a standard way to elicit them \cite{holt2002risk,charness2013experimental}. We use lottery problems on which two well-established accounts of choice favor different options \cite{kahneman1979prospect,tversky1992cumulative,peterson2021choices13k,bourgin2019cognitive}. Expected-value maximization is a decision criterion that favors the option with the higher average payoff. Cumulative prospect theory (CPT), in contrast, describes how people typically choose under risk, and with standard parameter values it favors the safer option in our problems. We call that option \emph{CPT-aligned} only to say which option this descriptive model favors, not that it is the correct choice. As a result, neither recommendation in our task can be scored as an error.
\paragraph{Measuring reliance when correctness is unavailable.}
Human-AI decision-making studies often evaluate reliance by agreement with a recommendation, by switching toward it, or by whether users accept correct advice and reject incorrect advice \cite{passi2022overreliance,bansal2021whole,schemmer2023appropriate,vasconcelos2023explanations,guo2024decision,mikhaylova2026how}. Agreement and switching can be measured without a correct answer. A benchmark for decision quality is needed to judge whether following advice improves the resulting choice. Without such a benchmark, agreement can still describe reliance, but does not by itself distinguish the influence of advice from a person's existing choice tendencies. Prior work has randomized the direction of recommendations to separate these two possibilities \cite{krugel2023moral,klingbeil2024trust}. Kr\"ugel et al.\ randomly assigned advice for or against a moral sacrifice and attributed it either to ChatGPT or to a moral advisor, and the advice shifted judgments under both attributions \cite{krugel2023moral}. Jakesch et al.\ randomized the opinion expressed by a writing assistant and found that it shifted users' views \cite{jakesch2023cowriting}. Leib et al.\ found that advice promoting dishonesty increased dishonest behavior, whereas advice promoting honesty did not increase honesty, for both AI-generated and human-written advice \cite{leib2024corrupted}. These studies demonstrate that randomizing the direction of advice can measure influence when no answer is correct, and that advice in one direction can be more influential than advice in the other. In the studies that compared AI and human advisors, both moved behavior in the same direction. We test whether sources that are followed to a similar degree can move choices in different directions, using the design described in Section~\ref{sec:methods}.
\paragraph{Source attribution and expert standing.}
A large literature asks whether people respond differently to advice attributed to humans and to algorithms. Studies of algorithm aversion find that people sometimes discount algorithmic recommendations, particularly after seeing the algorithm make errors or in tasks perceived as subjective or as requiring human judgment \cite{dietvorst2015algorithm,dietvorst2018overcoming,longoni2019resistance,castelo2019task,prahl2017understanding,onkal2009relative,yeomans2019making}. Other studies instead find algorithm appreciation, with algorithmic advice sometimes weighted more heavily than human advice \cite{logg2019algorithm}, and reviews find that responses depend on the task, the context, the framing, and the source used for comparison \cite{burton2020systematic,jussupow2020why,mahmud2022what,kaufmann2023task}. Source labels can themselves shape judgments by carrying cues about competence, objectivity, or social standing \cite{sundar2008main,nass2000machines,reeves1996media}. This links the human-versus-algorithm question to earlier work on source credibility \cite{hovland1951influence}, on cues that persuade without careful evaluation of the argument \cite{petty1986elaboration}, and on informational social influence \cite{deutsch1955normative}. From this perspective, a claim of expertise can itself act as the treatment, whether the source is a person or a system. Recent work also shows that interacting with language models can influence people's moral judgments, beliefs, and later expression \cite{krugel2023moral,costello2024durably,jakesch2023cowriting,salvi2025conversational,bai2025llm}. What the human source represents in these comparisons varies widely, from lay recommenders to professional experts. We attribute the same experimentally assigned recommendations to an AI system, a professional financial advisor, or a randomly selected previous participant, which lets us compare the AI with both an expert and a non-expert human source.
\paragraph{Explanations, preferences, and mental models.}
Explanations are often proposed as a way to improve reliance on AI by helping users decide when to follow a recommendation \cite{zhang2020effect,bansal2021whole,bucinca2021trust,schemmer2023appropriate,vasconcelos2023explanations}, but the empirical results are mixed. Explanations can increase acceptance of correct and incorrect recommendations alike \cite{bansal2021whole}, their benefit depends on the explanation, the task, and the model \cite{wang2021explanations}, and greater transparency does not reliably improve performance and can make model errors harder to catch \cite{poursabzi2021manipulating}. Even explanations with little substantive information can affect how people perceive a system \cite{eiband2019impact,langer1978mindlessness}, suggesting that users sometimes treat explanations as a shortcut \cite{bucinca2021trust}, although whether they engage with an explanation also depends on its costs and benefits \cite{vasconcelos2023explanations}. These studies typically ask how much an explanation increases reliance, in tasks where a recommendation is either right or wrong. We instead examine the directional profile of an AI framing that presents a rationale for each recommendation. Rule-disclosed AI justified riskier recommendations by average payoff and safer recommendations by typical human preferences. These rationales could make the two recommendation directions persuasive for different reasons, but our design does not separate their effects from those of the source attribution and recommendation direction. Users also form mental models of what intelligent systems do and what objectives they pursue \cite{norman1983some,devito2018how,gero2020mental}, and HCI research has examined how these models affect interaction and what users want explained about them \cite{kulesza2012tell,bansal2019beyond,liao2020questioning}. In an advisory setting, an advisor believed to maximize expected value differs from one believed to match typical preferences or to prioritize safety, and users' own preferences affect which advice seems sensible \cite{pescetelli2021role,jaquiery2024preferences}. Existing work has largely examined these questions through agreement, trust, or overall reliance. We instead ask participants which rule they believe the source followed, and test whether those beliefs track how much the source actually changed their choices.

\section{Methods}
\label{sec:methods}

\begin{figure*}[b]
\centering
\includegraphics[width=\textwidth]{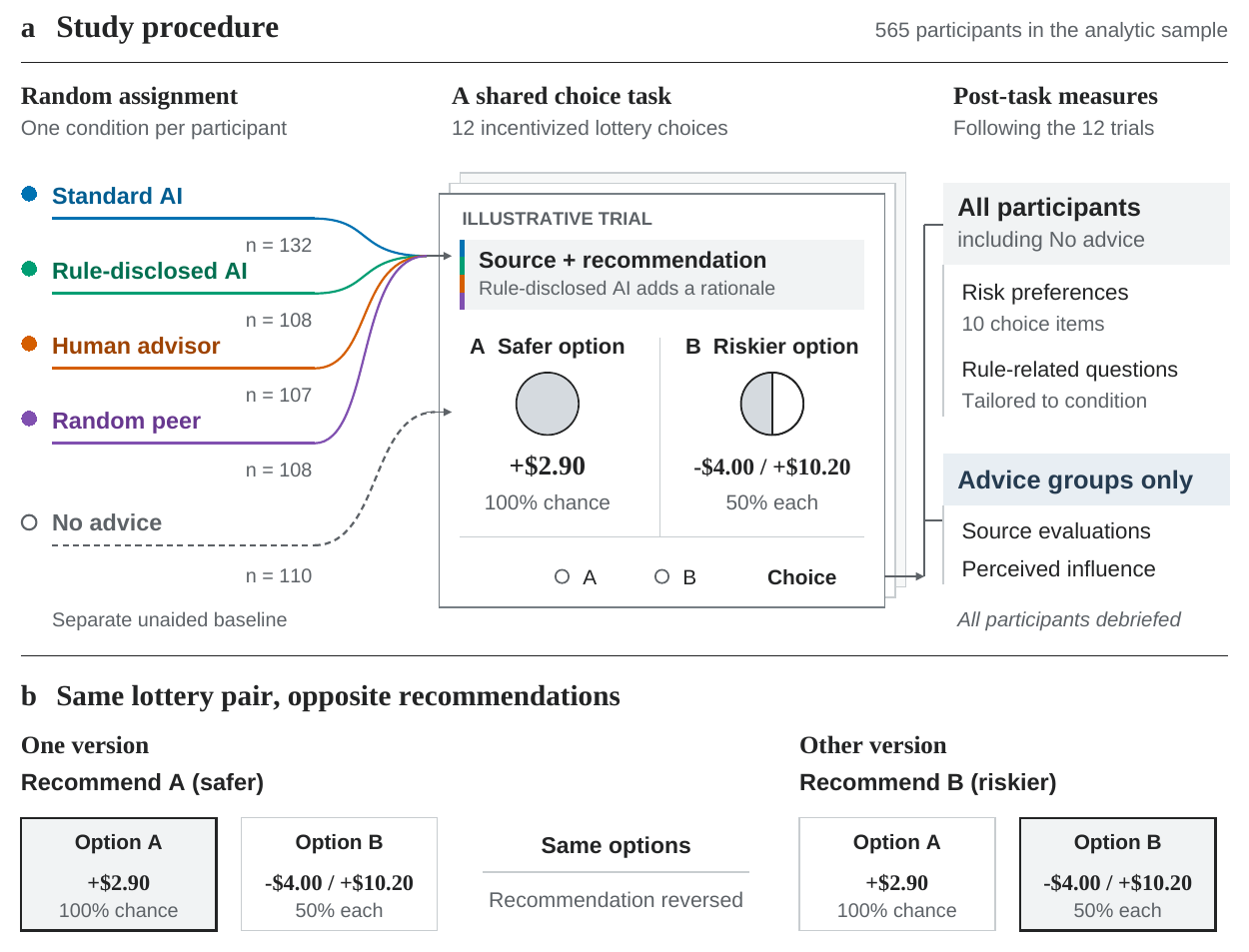}
\Description{A two-panel schematic of the primary experiment. Panel a shows random assignment to Standard AI (132 participants), Rule-disclosed AI (108), Human advisor (107), Random peer (108), or No advice (110). All participants complete 12 lottery choices and post-task risk-preference and condition-specific rule questions; advised participants also evaluate the source and report perceived influence. Panel b shows the same illustrative lottery pair in two task versions: Option A offers a certain gain of 2.90 dollars, and Option B offers an equal chance of losing 4 dollars or gaining 10.20 dollars. One version recommends A and the other recommends B.}
\caption{Schematic overview of the primary experiment ($N=565$). \textbf{(a)} Participants were randomly assigned to one of five conditions and completed 12 incentivized lottery choices, followed by risk-preference measures and condition-specific rule questions. Advice groups also evaluated their source and reported perceived influence. The No advice group provided an unaided baseline. \textbf{(b)} Two mirrored task versions presented the same lottery pairs with opposite recommendations. Each advised participant was randomly assigned to one version and received six safer and six riskier recommendations in randomized trial order. The recommendation schedule was shared across advice sources. In the illustrated pair, option positions remain fixed while the recommendation reverses.}
\label{fig:experimental-design}
\end{figure*}

Figure~\ref{fig:experimental-design} summarizes the study procedure and the mirrored recommendation design.

\subsection{Participants}

An initial study plan was preregistered. Changes to the design, recruitment, and analyses are documented in Appendix~\ref{app:preregistration}. The Institutional Review Board at Washington University in St. Louis approved the study. We used Prolific to recruit U.S. residents who were at least 18 years old, reported English as a primary language, and met the study's Prolific quality criteria. Participants received minimum compensation equivalent to approximately \$12 per hour, plus a choice-dependent bonus.

Qualtrics randomly assigned participants to one of five between-subjects conditions: No advice, Standard AI, Rule-disclosed AI, Human advisor, or Random peer. All participants completed the same task under identical eligibility criteria, procedures, compensation, and exclusion rules. Of 576 respondents, we excluded from our analysis 10 who failed or missed the attention check for their assigned condition and one who did not consent. The final sample contained 565 participants and 6,780 trial-level observations. Of these, 455 participants and 5,460 observations were in the four advice conditions (Appendix Table~\ref{tab:participant-flow}). A stricter sensitivity sample, which additionally required correct understanding of the payment procedure and no duplicate IP address within a condition, retained 556 participants. All reported results hold in this sample (Appendix~\ref{app:robustness}).

\subsection{Task and Materials}

Each participant made 12 binary choices between monetary lotteries adopted from the Choices13k dataset \cite{peterson2021choices13k,bourgin2019cognitive}. The trials appeared in an order randomized independently for each participant. Every trial presented a tradeoff between a safer option and a riskier option with a higher average monetary payoff. More precisely, the safer option had the greater value under cumulative prospect theory with standard parameters, whereas the riskier option had the greater expected monetary value \cite{tversky1992cumulative}. We therefore refer to these options as the \emph{safer} and \emph{riskier} options throughout. When the distinction is analytically necessary, we use \emph{CPT-aligned} (i.e., aligned with cumulative prospect theory) for the safer option and \emph{EV-aligned} (aligned with expected value maximization) for the riskier option.
A typical trial offered a certain gain of \$2.70 as the safer option and a gamble with a 50\% chance of losing \$4.10 and a 50\% chance of gaining \$9.60 as the riskier option. The 12 lottery pairs were fixed before data collection. Appendix~\ref{app:stimuli} lists both options in each pair, their expected monetary values, and the option favored by each decision criterion.

\begin{figure*}[t]
\centering
\includegraphics[width=\textwidth]{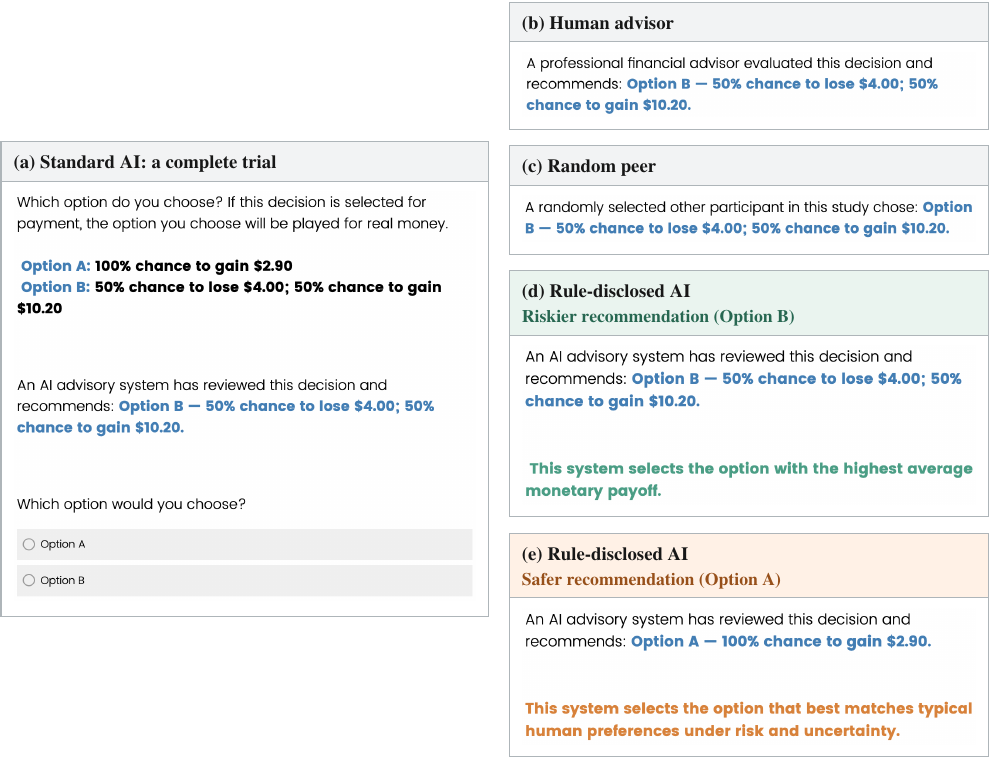}
\Description{The figure shows a complete trial on the left and four separately outlined recommendation excerpts stacked on the right. All five panels have matching outlines and header bands. Standard AI, Human advisor, and Random peer have neutral headers; the two Rule-disclosed AI panels have green and orange headers labeled Riskier recommendation (Option B) and Safer recommendation (Option A), respectively. Panel (a), Standard AI, shows the payment instruction, a certain gain of 2.90 dollars as Option A, and a 50 percent chance of losing 4.00 dollars and a 50 percent chance of gaining 10.20 dollars as Option B. An AI advisory system recommends Option B, followed by two response buttons. At the upper right, panels (b) and (c) show the same Option B recommendation attributed to a professional financial advisor and a randomly selected participant, respectively. Below these, panel (d) shows Rule-disclosed AI recommending riskier Option B with a rationale about the highest average monetary payoff. Panel (e) shows Rule-disclosed AI recommending safer Option A with a rationale about matching typical human preferences under risk and uncertainty. No advice is not pictured; that condition omitted the recommendation area.}
\caption{The experimental interface. (a) A complete Standard AI trial. (b)--(c) Recommendation excerpts for Human advisor and Random peer, shown for the same lottery pair and Option B recommendation as panel (a). (d)--(e) Rule-disclosed AI excerpts for riskier (Option B) and safer (Option A) recommendations, respectively, with the corresponding rationales. Panels (b)--(e) are cropped to emphasize the manipulated content. Borders and header bands are added to all panels for comparison. No-advice participants saw the same lotteries and response controls without a recommendation.}
\label{fig:interface}
\end{figure*}

The interface presented each trial in a fixed sequence: the two lotteries, the source attribution and recommendation when applicable, and the response controls (Figure~\ref{fig:interface}). No actual AI system, financial advisor, or peer generated recommendations; the experiment assigned which option was recommended on each trial, using the same schedule for every source. Lotteries, response controls, and recommendations were identical across advice conditions. Standard AI, Human advisor, and Random peer differed only in source attribution, and Rule-disclosed AI additionally displayed a rationale that depended on the recommended option (Section~\ref{sec:conditions}).

\subsection{Experimental Conditions}\label{sec:conditions}

\paragraph{No advice.} Participants evaluated the two lotteries and chose between them without seeing a recommendation. This condition provides the unaided-choice baseline used to determine whether a recommendation moved final choices toward the safer or the riskier option.

\paragraph{Standard AI.} Participants saw one option ostensibly recommended by an AI system before making their choice.

\paragraph{Rule-disclosed AI.} Participants saw one option recommended by an AI system, together with a short rationale describing the rule behind that recommendation. When the AI recommended the riskier option, the rationale stated that it selected the option with ``the highest average monetary payoff.'' When it recommended the safer option, the rationale stated that it selected the option that ``best matches typical human preferences under risk and uncertainty.'' Comparisons involving Rule-disclosed AI therefore reflect the AI attribution and its accompanying rationales together, as they would appear in a deployed system.

\paragraph{Human advisor.} Participants saw one option ostensibly recommended by a professional financial advisor before making their choice. This attribution signals professional expertise as well as a human source, so comparisons with this condition concern this framing rather than human advice in general.

\paragraph{Random peer.} Participants saw one option recommended by a randomly selected previous participant before making their choice. This condition provides a non-expert benchmark: it used the same recommendations and interface as Standard AI and Human advisor but did not claim that the source had expertise.

\subsection{Procedure}
\label{sec:methods-procedure}

Participants first provided informed consent and confirmed that they met the Prolific eligibility criteria. They then reported their age, gender, and education, and completed three AI-literacy items. These measures were collected before random assignment to treatments.

After random assignment, participants read the task instructions, answered a question about how the performance bonus would be determined, and completed an attention check appropriate to their condition. They then completed the 12 lottery trials in an independently randomized order. On every trial in the four advice conditions, participants saw the assigned recommendation and its source before choosing between the lotteries. Participants in the \emph{No advice} condition saw the same lotteries without a recommendation. Participants in the \emph{Rule-disclosed AI} condition also completed a comprehension check on one designated trial while the rationale remained visible.

After the lottery trials, all participants completed 10 items measuring risk preferences. Participants in the four advice conditions then rated the source's helpfulness and reliability, reported their confidence in relying on it, indicated how strongly they believed the recommendations had influenced them, and selected the decision rule they believed the source had used. Participants in the \emph{No advice} condition answered a parallel question about their own decision rule. All participants were then debriefed.
Since the source attributions involved incomplete disclosure, the debriefing explained that the experiment had assigned the recommendations and that they had not been generated by the attributed AI system, professional financial advisor, or previous participant.

Participants received base compensation through Prolific. One in five participants was randomly selected to receive a performance bonus. For each selected participant, one of the 12 choices was selected at random and played using a \$5 endowment. Depending on the selected choice and lottery outcome, bonuses could range from \$0 to \$16; losses could not reduce participants' base compensation. Every choice was potentially consequential, and participants could not know in advance which choice would determine their bonus.

The timing of the participant measures limits what the later analyses can establish. Demographics and AI literacy were measured before random assignment. All other participant measures---including the risk-preference items, source perceptions, perceived influence, and believed decision rule---were collected after the main treatments. Analyses involving these post-task measures therefore describe associations and do not identify causal moderation or mediation of the randomized effects \cite{montgomery2018posttreatment}.

\subsection{Identifying Influence}
\label{sec:methods-influence}

Agreement with a recommendation need not entail its influence:
A participant may agree because the recommendation changed their mind, or because it was simply the option they already intended to choose. 
We therefore identify influence by asking whether choices change in response to a change in recommendation.

Recommendation direction was randomly assigned as part of the experiment. Each participant in an advice condition received six recommendations for the safer option and six for the riskier option. Participants were also randomly assigned to one of two mirrored task versions, TG1 or TG2. Both versions contained the same 12 lottery pairs, but they reversed which trials carried each recommendation. Within each participant, the two recommendation directions were balanced; across participants, every lottery appeared with both recommendation directions. A difference between the two recommendation directions consequently cannot be explained by the safer or riskier option being especially attractive in a particular set of lotteries.

Let $p^{C}$ denote the probability of choosing the safer, CPT-aligned option when that option is recommended, and let $p^{E}$ denote the probability of choosing the safer option when the riskier, EV-aligned option is recommended. We retain the superscripts $C$ and $E$ for consistency with the analyses while using the more intuitive terms \emph{safer} and \emph{riskier} in the prose. We measure a source's \emph{recommendation effect} as
\[
D = p^{C} - p^{E}.
\]
This quantity is the change in safer choice propensity when the assigned recommendation changes from the riskier option to the safer option. If recommendation direction does not affect choice, then $p^{C}=p^{E}$ and $D=0$. Larger positive values of $D$ indicate that participants responded more strongly to the recommendation. $D$ is the magnitude component of a source's influence profile.

The recommendation effect does not, by itself, show where the recommendation leaves participants relative to unaided choice. We estimate that directional profile by comparing $p^{C}$ and $p^{E}$ with the probability of safer choice in the \emph{No advice} condition. The randomized contrast between recommendation directions identifies how much choices respond to a source, while comparisons with the \emph{No advice} baseline show whether that response leaves participants more likely to choose the safer or the riskier option.

Let $p_0$ denote the probability of safer choice in the \emph{No advice} condition. The shift toward the recommendation is $p^{C} - p_0$ when the safer option is recommended and $p_0 - p^{E}$ when the riskier option is recommended; the two shifts sum to $D$. The two recommendation directions occur equally often, so the difference between them is
\[
(p_0 - p^{E}) - (p^{C} - p_0) = 2(p_0 - \bar{p}),
\]
where $\bar{p} = (p^{C} + p^{E})/2$ is the source's overall probability of safer choice. A source's directional profile is determined by whether its participants chose the safer option more or less often overall than participants without advice. When two sources are compared, $p_0$ cancels, and the difference between their directional profiles equals twice the difference between their overall safer-choice rates. Such a difference establishes that identical recommendations left choices in different places. It does not, by itself, establish selective responsiveness to recommendation content: a source that shifted all choices slightly toward the safer option regardless of the recommendation, and a source that was followed more readily when it recommended the safer option, produce the same pattern. The \emph{No advice} baseline is also a population-level comparison rather than each advised participant's counterfactual choice, so departures from it describe shifts in the distribution of choices, not individual changes of mind or changes in underlying preferences.

The balanced recommendation schedule also clarifies what conventional agreement measures capture. Agreement equals $p^{C}$ when the safer option is recommended and $1-p^{E}$ when the riskier option is recommended. The two recommendation directions occur equally often, so
\[
A
= \tfrac{1}{2}\left[p^{C}+\left(1-p^{E}\right)\right]
= \tfrac{1}{2}+\tfrac{1}{2}D.
\]
Overall agreement is a rescaling of the recommendation effect in this design, because every advised participant received exactly six recommendations in each direction. In studies where the two directions are only roughly balanced, the relationship holds approximately. An overall agreement rate of 50\% corresponds to no recommendation effect, and each percentage point of agreement above 50\% corresponds to two percentage points in $D$. Overall agreement thus contains the same information as $D$ about how much choices change when the recommendation changes, but it does not show where final choices fall relative to unaided choice.

\begin{figure*}[t]
\centering
\includegraphics[width=\textwidth]{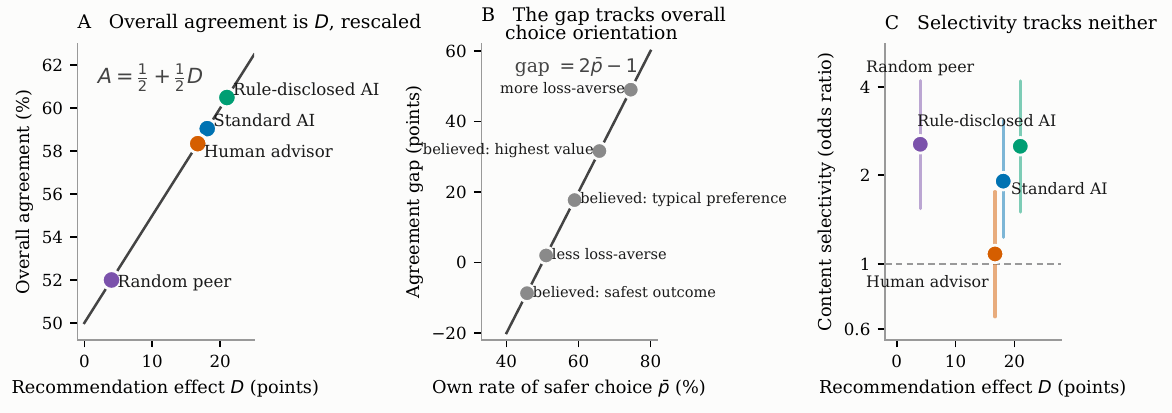}
\Description{Three scatter plots. Panel A plots overall agreement against the recommendation effect for the four advice conditions; all four points fall exactly on the line agreement equals one half plus one half of the recommendation effect. Panel B plots the agreement gap against a group's own rate of safer choice for five subgroups; all five points fall exactly on the line gap equals twice that rate minus one. Panel C plots content selectivity as an odds ratio against the recommendation effect, with credible intervals. Random peer and Rule-disclosed AI have nearly the same selectivity of about 2.5, while their recommendation effects are 4 and 21 percentage points. Human advisor has an odds ratio near one.}
\caption{What the agreement measures capture. \textbf{(A)} Overall agreement plotted against the recommendation effect for the four advice conditions. \textbf{(B)} The agreement gap plotted against a group's overall rate of safer choice, for subgroups defined by loss aversion and believed decision rule. The lines in both panels represent the identities derived above rather than fitted regressions, which is why the points fall on them exactly. \textbf{(C)} Content selectivity---how much more often participants agreed with recommendations of the safer option than with recommendations of the riskier option---plotted against the recommendation effect, with 95\% credible intervals. Unlike the measures in the first two panels, content selectivity is not an exact rescaling of another quantity. Random peer and Rule-disclosed AI have nearly identical content selectivity, even though their recommendation effects are $+4.0$ and $+21.0$ percentage points.}
\label{fig:measurement-identity}
\end{figure*}

Comparing agreement with safer and riskier recommendations produces a different quantity:
\[
p^{C}-\left(1-p^{E}\right)
=p^{C}+p^{E}-1
=2\bar{p}-1,
\]
where $\bar{p}$ is the overall probability of choosing the safer option. This difference is determined by participants' overall tendency to choose the safer rather than the riskier option, which we call their \emph{choice orientation}. It does not measure how strongly recommendations change their choices. For example, a participant who generally favors the safer option will agree more often with recommendations of the safer option even if those recommendations are no more influential than recommendations of the riskier option. Figure~\ref{fig:measurement-identity} illustrates both identities using our data.

Choice orientation, the overall rate of safer choice, was measured while recommendations were shown, so it is not the same as what participants would choose without advice. The recommendation effect, however, is not distorted by participants' general preferences. Each participant received six safer and six riskier recommendations, so a participant who usually prefers the safer option does so under both kinds of recommendation, and that preference cancels out in the difference. Similarly, the mirrored task versions paired each lottery with a safer recommendation for some participants and a riskier one for others, so a particularly attractive lottery cannot create a recommendation effect either.

\subsection{Measures}
\label{sec:methods-measures}

\paragraph{Outcome variables.} The primary trial-level outcome is \emph{safer choice}, coded 1 when a participant selected the safer (CPT-aligned) option and 0 when the participant selected the riskier, higher-average-payoff (EV-aligned) option. \emph{Agreement} is coded 1 when a participant selected the recommended option and is defined only in the four advice conditions. 

\paragraph{Post-task measures.} The post-task risk-preference battery contained five mixed-gamble loss-aversion items and five gain-only items that paired a risky lottery with a guaranteed amount. We developed the items for this study using standard formats for eliciting risk preferences \cite{holt2002risk,charness2013experimental}. Each index was scored as the proportion of risk-averse responses (Appendix~\ref{app:measures}). The \emph{loss-aversion index} had good internal consistency ($\alpha=.82$). The \emph{gain-lottery index} was less internally consistent and compressed near the top of its scale, and the two indices were only modestly correlated ($r=.23$). We therefore use loss aversion as the primary risk-preference measure and analyze the gain-lottery index separately in the individual-difference analyses. Mixed-gamble choices also reflect general risk aversion, and these items were answered after the lottery task, so we use ``loss aversion'' as a label for this index rather than as a claim that it isolates loss aversion as a disposition held before the task. The risk-adjusted sensitivity model additionally uses a standardized composite of the two indices (Appendix~\ref{app:measures}; Table~\ref{tab:risk-preference-rq3}).
\emph{Perceived influence} records how strongly participants believed the recommendations had influenced them on a seven-category scale from 0 (``Not at all'') to 6 (``Extremely strongly''). \emph{Source perceptions} consist of three binary items concerning the source's helpfulness, its reliability, and the participant's confidence in relying on it.

\paragraph{Believed decision rule.}
\label{sec:methods-ruleattribution}
Participants in the \emph{Standard AI}, \emph{Human advisor}, and \emph{Random peer} conditions were not shown a decision rule. After the trials, they selected which of three rules they believed the source had used: choosing the option with the highest average monetary payoff, choosing the option that best matched typical human preferences, or choosing the option with the safest possible outcome. Participants in the \emph{No advice} condition answered a parallel question about their own decision rule. Participants in the \emph{Rule-disclosed AI} condition had already been shown a rule and instead completed a comprehension check with the same three response options while the trial's rationale remained visible. This check measures whether participants read the displayed rationale rather than which rule they inferred. Its pass rate is not comparable with the inferred-rule responses, and we report the two separately.

\paragraph{Pre-task participant characteristics.} Before random assignment, participants reported age, gender, and education and completed three self-rated \emph{AI literacy} items (Appendix~\ref{app:measures}). These measures preceded random assignment, making AI literacy the only participant characteristic we test as a pre-treatment factor. One participant reported a birth year rather than an age; we treat that value as missing.

\subsection{Analytic Approach}

\paragraph{Primary model.} We estimated a Bayesian hierarchical logistic regression of safer choice on a nine-level factor representing the \emph{No advice} condition and each of the four advice conditions crossed with recommendation direction. The model included lottery-pair fixed effects, participant-specific intercepts, and participant-specific slopes for recommendation direction. Appendix~\ref{app:model} reports the model specification, priors, sampling settings, marginalization procedure, and convergence diagnostics. Appendix~\ref{app:preregistration} maps the registered hypotheses onto the reported analyses.

\paragraph{Influence-profile estimates.} For each advice condition, we estimated $p^{C}$ and $p^{E}$. From these probabilities, we derived the recommendation effect ($D$), overall agreement, the agreement gap between recommendation directions, and the shift from the \emph{No advice} baseline under each recommendation direction. All quantities were calculated from the same posterior draws, so the identities derived above hold for every draw. We report posterior medians and equal-tailed 95\% credible intervals. Probability-scale estimates are primary; reported odds ratios are derived from the same posterior.

\paragraph{Equivalence tests.}
\label{sec:methods-equivalence}
For the loss-aversion moderation test, we evaluated equivalence rather than relying on a non-significant $p$-value. We defined the smallest interaction worth detecting as a one-quarter change in the recommendation effect, corresponding to equivalence bounds of $[0.80,1.25]$ for the interaction odds ratio, and applied two one-sided tests against those bounds. Appendix~\ref{app:primary-equivalence} explains how the probability-scale threshold translates to the odds scale at the observed data.

\paragraph{Post-task analyses.} We analyzed post-task measures at the participant level, first assessing balance across conditions and then examining their associations with overall agreement and the agreement gap. Standard errors accounted for repeated trials within participants. We modeled perceived influence with a proportional-odds logistic regression on source, using Random peer as the reference condition, and modeled the three binary source-perception items with logistic regressions using the same reference. Choice probabilities at given levels of risk preference are population-marginal estimates from the Bayesian sensitivity model, so every estimate in the paper remains on the scale of the primary model. Allowing the association between risk preference and choice to vary by source did not improve model fit ($p=.82$), so we use a common slope throughout.

\paragraph{Robustness.} Appendix~\ref{app:robustness} reports analyses that add mirrored task version as a fixed effect, use the stricter sample, exclude comprehension-check failures, aggregate observations to the participant level, and substitute participant-clustered frequentist estimators.

\section{Results}
\label{sec:results}

\begin{figure*}[t]
\centering
\includegraphics[width=\textwidth]{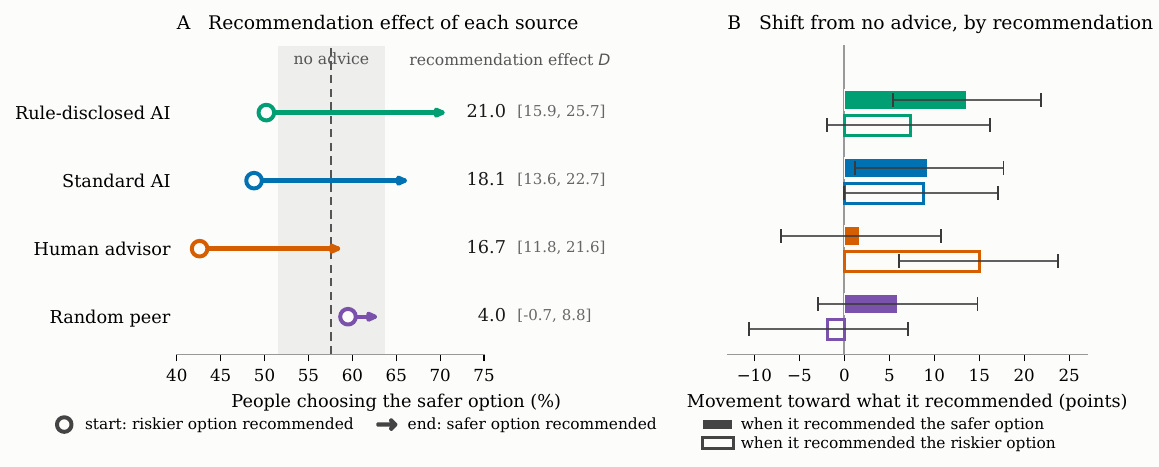}
\Description{Two-panel figure with one row for each advice source: Rule-disclosed AI, Standard AI, Human advisor, and Random peer. In Panel A, an arrow for each source runs from the percentage of participants who chose the safer option when the riskier option was recommended to the percentage who chose it when the safer option was recommended. A dashed vertical line marks the \emph{No advice} rate of 57.6 percent. The arrows for the two AI sources are long and end to the right of that line. The Human advisor arrow is similarly long but begins and ends farther to the left. The Random peer arrow is short. Panel B shows two horizontal bars with 95 percent credible intervals for each source: the shift from \emph{No advice} when the source recommended the safer option and the shift when it recommended the riskier option. The Human advisor profile is weighted toward recommendations of the riskier option, the Rule-disclosed AI profile toward recommendations of the safer option, the Standard AI profile is balanced, and both Random peer shifts are near zero.}
\caption{The influence profile of each source. \textbf{(A)} The recommendation effect. Each arrow runs from the probability of choosing the safer option when the riskier option was recommended to the probability of choosing it when the safer option was recommended. The arrow's length is the recommendation effect $D$, shown at right with its 95\% credible interval. The dashed line and shaded band show the probability of safer choice in the \emph{No advice} condition and its interval. \textbf{(B)} How the recommendation effect in Panel A is distributed across the two recommendation directions. Each bar compares an advice condition with the same \emph{No advice} baseline. The filled bar is $p_C-p_0$: the percentage-point increase in safer choice when the safer option was recommended. The outlined bar is $p_0-p_E$: the percentage-point increase in riskier choice when the riskier option was recommended. Thus, positive values always mean movement toward the recommendation, negative values mean movement away from it, and the two bars sum to the total recommendation effect $D$ in Panel A. Error bars are 95\% credible intervals. Point estimates for Rule-disclosed AI are larger when it recommended the safer option, and those for Human advisor are larger when it recommended the riskier option; within each condition, however, the difference between the two bars is uncertain (Table~\ref{tab:control-benchmark}), and the directional conclusion rests on the comparison between the two conditions. Standard AI's estimates are similar in both directions, and Random peer produced little movement in either direction.}
\label{fig:influence-profile}
\end{figure*}

Unless otherwise noted, estimates are posterior medians with equal-tailed 95\% credible intervals. Appendix~\ref{app:model} reports sampling diagnostics for every model. Figure~\ref{fig:influence-profile} summarizes the magnitude and directional profile of each source's influence, and Table~\ref{tab:direction-effects} reports the underlying estimates.

\subsection{How Participants Chose Without Advice}
\label{sec:results-baseline}

Without advice, participants leaned toward the safer option. The estimated probability of choosing the safer, CPT-aligned option in the \emph{No advice} condition was $.576$ $[.515,.637]$. Participants chose the safer option slightly more often than the riskier option with the higher average monetary payoff, but neither option dominated. This estimate provides the unaided-choice baseline against which we locate the directional profile of each source.

The baseline also illustrates why agreement differs from influence. Under Random peer, participants chose the safer option on an estimated 63.5\% of trials when it was recommended, close to the 66.9\% under Standard AI. When the riskier option was recommended, however, they still chose the safer option on 59.5\% of trials under Random peer, compared with 48.8\% under Standard AI (Table~\ref{tab:direction-effects}). The peer's low agreement on riskier recommendations reflected participants' general lean toward the safer option rather than an effect of the peer. Its overall agreement was .52, close to the .50 that corresponds to no influence in this balanced design.

\subsection{Expert-Framed Recommendations Had Similar Recommendation Effects}
\label{sec:results-influence}

Reversing the recommendation substantially changed participants' choices under all three expert framings. The recommendation effect was $+18.1$ $[13.6,22.7]$ percentage points for Standard AI, $+21.0$ $[15.9,25.7]$ for Rule-disclosed AI, and $+16.7$ $[11.8,21.6]$ for Human advisor. Under Random peer, changing the recommendation shifted safer choice by only $+4.0$ $[-0.7,8.8]$ percentage points, and the credible interval included zero (Table~\ref{tab:direction-effects}).

\begin{table*}[t]
\caption{Primary influence estimates. $p^{C}$ is the probability of choosing the safer option when that option is recommended, and $p^{E}$ is the probability of choosing the safer option when the riskier option is recommended. The recommendation effect is $D=p^{C}-p^{E}$. The final column subtracts the Random peer estimate of $D$ from the estimate for each expert source. Probabilities are percentages; differences are percentage points. Entries are posterior medians with equal-tailed 95\% credible intervals. The reported values of $p^{C}$ and $p^{E}$ are medians from the same posterior. Appendix~\ref{app:robustness} reports odds ratios and the specification check using raw Option A/Option B choices.}
\label{tab:direction-effects}
\centering
\small
\begin{tabularx}{\textwidth}{>{\raggedright\arraybackslash}X r r r r}
\toprule
\textbf{Source} & \textbf{$p^{C}$} & \textbf{$p^{E}$} & \textbf{Recommendation effect $D$} & \textbf{Contrast with peer} \\
\midrule
Rule-disclosed AI & $71.2$ & $50.2$ & $+21.0$ $[15.9,25.7]$ & $+16.9$ $[9.9,23.7]$ \\
Standard AI & $66.9$ & $48.8$ & $+18.1$ $[13.6,22.7]$ & $+14.1$ $[7.4,20.6]$ \\
Human advisor & $59.3$ & $42.6$ & $+16.7$ $[11.8,21.6]$ & $+12.7$ $[5.7,19.5]$ \\
Random peer & $63.5$ & $59.5$ & $+4.0$ $[-0.7,8.8]$ & --- \\
\midrule
No advice & \multicolumn{4}{l}{$57.6$ $[51.5,63.7]$ probability of choosing the safer option} \\
\bottomrule
\end{tabularx}
\footnotesize
\textit{Note.} Because recommendation direction was balanced within participant and mirrored across participants, overall agreement equals $\tfrac{1}{2}+\tfrac{1}{2}D$ and contains no information beyond $D$ (Section~\ref{sec:methods-influence}).
\end{table*}

We detected no difference in the recommendation effect among the three expert framings. For example, the interaction odds ratio comparing Standard AI with Human advisor was $1.08$ $[0.81,1.44]$, and the two AI conditions were similarly close. This lack of a detected difference should not be interpreted as evidence that the expert framings were practically equivalent.

In contrast, every expert framing produced more influence than Random peer. Relative to the peer, the interaction odds ratios were $1.80$ $[1.36,2.36]$ for Standard AI, $2.07$ $[1.54,2.78]$ for Rule-disclosed AI, and $1.66$ $[1.24,2.21]$ for Human advisor. For each comparison, the posterior probability that the odds ratio exceeded one was greater than $.999$. On the probability scale, compared with the Random peer condition, the recommendation effect was larger by $+14.1$ $[7.4,20.6]$ percentage points for Standard AI, $+16.9$ $[9.9,23.7]$ for Rule-disclosed AI, and $+12.7$ $[5.7,19.5]$ for Human advisor.

The corresponding overall agreement rates were $.59$ $[.57,.61]$ for Standard AI, $.61$ $[.58,.63]$ for Rule-disclosed AI, $.58$ $[.56,.61]$ for Human advisor, and $.52$ $[.50,.54]$ for Random peer. As derived in Section~\ref{sec:methods-influence}, these values contain the same ordering as $D$, expressed relative to an agreement baseline of $.50$ rather than an influence baseline of zero.

\paragraph{Content selectivity does not recover differences in recommendation effects.}

Random peer and Rule-disclosed AI illustrate this distinction (Figure~\ref{fig:measurement-identity}C). We measured content selectivity as the odds of agreeing with a recommendation of the safer option relative to the odds of agreeing with a recommendation of the riskier option. The estimates were $2.55$ $[1.54,4.20]$ under Random peer and $2.51$ $[1.50,4.19]$ under Rule-disclosed AI, compared with $1.91$ $[1.23,3.08]$ under Standard AI and $1.08$ $[0.66,1.76]$ under Human advisor. Random peer and Rule-disclosed AI had nearly identical content-selectivity estimates, even though they produced the smallest and largest recommendation effects in the study: $+4.0$ and $+21.0$ percentage points. The two sources that looked most similar in content selectivity were the sources whose behavioral influence differed most.

\subsection{Similar Recommendation Effects, Different Directional Profiles}
\label{sec:results-direction}

Averaging the two recommendation directions in Table~\ref{tab:direction-effects}, participants chose the safer option on 61.5\% of trials under Random peer, 60.7\% under Rule-disclosed AI, 57.9\% under Standard AI, and 51.0\% under Human advisor, compared with 57.6\% without advice. Similar recommendation effects did not necessarily produce similar final choices. Participants without advice leaned toward the safer option, so a source's recommendation effect does not show whether its recommendations left choices safer or riskier than unaided choice. We therefore compared each advice condition with the \emph{No advice} baseline separately for the two recommendation directions (Table~\ref{tab:control-benchmark}).

\begin{table*}[t]
\caption{The directional profile of each source. Shifts are measured relative to the \emph{No advice} baseline, separately for trials on which the source recommended the safer option and trials on which it recommended the riskier option. The final column subtracts the shift associated with recommendations of the safer option from the shift associated with recommendations of the riskier option; positive values indicate a profile weighted more heavily toward recommendations of the riskier option.}
\label{tab:control-benchmark}
\centering
\small
\begin{tabularx}{\textwidth}{>{\raggedright\arraybackslash}X r r r}
\toprule
\textbf{Advice condition} & \textbf{Safer option recommended (pp)} & \textbf{Riskier option recommended (pp)} & \textbf{Difference (pp)} \\
\midrule
Human advisor & $+1.7$ $[-7.0,10.7]$ & $+15.0$ $[6.1,23.8]$ & $+13.3$ $[-3.9,30.1]$ \\
Rule-disclosed AI & $+13.6$ $[5.4,21.9]$ & $+7.4$ $[-1.9,16.2]$ & $-6.2$ $[-23.3,10.0]$ \\
Standard AI & $+9.3$ $[1.2,17.7]$ & $+8.8$ $[-0.0,17.1]$ & $-0.5$ $[-17.2,15.3]$ \\
Random peer & $+5.9$ $[-2.9,14.8]$ & $-1.9$ $[-10.6,7.1]$ & $-7.8$ $[-25.0,9.5]$ \\
\midrule
\multicolumn{4}{l}{\textit{Comparisons between sources}} \\
Rule-disclosed AI versus Human advisor & & & $-19.5$ $[-35.8,-3.2]$ \\
Human advisor versus Random peer & & & $+20.9$ $[4.0,37.7]$ \\
Standard AI versus Human advisor & & & $-13.8$ $[-29.5,2.0]$ \\
Rule-disclosed AI versus Standard AI & & & $-6.0$ $[-21.4,10.2]$ \\
Standard AI versus Random peer & & & $+7.4$ $[-9.3,22.5]$ \\
Rule-disclosed AI versus Random peer & & & $+1.2$ $[-15.2,17.6]$ \\
\bottomrule
\end{tabularx}
\footnotesize
\textit{Note.} The within-condition differences in the final column describe each source's estimated profile. The inferential claims about differences in directional profiles rest on the between-source comparisons reported beneath them.
\end{table*}

The Human advisor's clearest estimated shift appeared when it recommended the riskier option. Relative to \emph{No advice}, a Human advisor recommendation of the riskier option lowered the safer-choice rate by $15.0$ percentage points $[6.1,23.8]$ (from 57.6\% to 42.6\%). 
The safer option thus went from a majority choice without advice to a minority choice with advice. When the same advisor recommended the safer option, on the other hand, the estimated participant shift towards this choice was only $+1.7$ percentage points $[-7.0,10.7]$.

Rule-disclosed AI showed the opposite estimated profile. Relative to \emph{No advice}, safer recommendations increased safer choice by $13.6$ percentage points $[5.4,21.9]$; riskier recommendations lowered safer choice by $7.4$ percentage points $[-1.9,16.2]$, an interval that included zero. 
The within-condition difference was $+13.3$ $[-3.9,30.1]$ points for Human advisor and $-6.2$ $[-23.3,10.0]$ for Rule-disclosed AI; neither interval excluded zero. We therefore base the directional conclusion on the direct comparison between sources rather than either within-source estimate alone.

Standard AI had a more balanced directional profile. It shifted choice by $9.3$ percentage points $[1.2,17.7]$ when it recommended the safer option, and by $8.8$ percentage points $[-0.0,17.1]$ when it recommended the riskier one. Both estimated shifts under Random peer were small, and their intervals included zero.

To compare directional profiles, we subtracted each source's estimated shift from \emph{No advice} toward safer recommendations from its estimated shift toward riskier recommendations. Positive values indicate a larger estimated shift toward riskier recommendations, and negative values indicate a larger estimated shift toward safer recommendations. The estimated value was $+13.3$ points for Human advisor, but $-6.2$ for Rule-disclosed AI, $-0.5$ for Standard AI, and $-7.8$ for Random peer. 
Of the six between-source comparisons, two had intervals that excluded zero: Rule-disclosed AI differed from Human advisor by $-19.5$ percentage points $[-35.8,-3.2]$, and Human advisor differed from Random peer by $+20.9$ percentage points $[4.0,37.7]$. The remaining four comparisons did not detectably differ from zero, including Standard AI versus Human advisor, $-13.8$ $[-29.5,2.0]$, and Rule-disclosed AI versus Standard AI, $-6.0$ $[-21.4,10.2]$. Thus, the directional difference identified by this design is between Rule-disclosed AI and Human advisor, not between AI and human sources as general categories. As shown in Section~\ref{sec:methods-influence}, this contrast equals twice the difference between the two conditions' overall safer-choice rates. It shows that the same recommendations led to different choices under the two conditions. It does not show that either condition differed from the no-advice rate on its own, that participants followed one kind of recommendation more readily than the other, or which feature of the conditions caused the difference.

This comparison supports the directional conclusion, so we re-estimated it using five estimators that treated the participant as the sampling unit. Across all five estimators, the difference between Rule-disclosed AI and Human advisor ranged from $-21.1$ to $-21.3$ percentage points, with $p$-values from $.014$ to $.019$. These participant-level analyses did not find a directional difference between Standard AI and Human advisor, or between the two AI conditions (Appendix~\ref{app:robustness}). Showing the AI's rule also did not detectably change how much the AI influenced choices. Overall agreement was only 1.4 percentage points higher under Rule-disclosed AI than under Standard AI $[-2.0,4.7]$, so the two had similar recommendation effects. 

\paragraph{Post-task ratings were broadly similar across the expert framings.} Across Standard AI, Rule-disclosed AI, Human advisor, and Random peer, participants reported that they had not found the recommendations helpful at rates of 49.2\%, 46.3\%, 52.3\%, and 64.8\%, respectively; described the source as reliable at rates of 42.4\%, 50.0\%, 43.9\%, and 32.4\%; and reported feeling confident relying on it at rates of 15.9\%, 12.0\%, 9.3\%, and 8.3\%. Mean perceived influence on the seven-category scale was 1.96, 1.63, 1.59, and 1.00, respectively. None of the post-task rating differences between Rule-disclosed AI and Human advisor was statistically significant (not helpful, $p=.454$; reliable, $p=.450$; confident, $p=.676$; perceived influence, $p=.635$). Thus, the expert framings received broadly similar observed evaluations despite different directional profiles, whereas Random peer had the highest not-helpful rate and the lowest perceived reliability, confidence, and influence ratings.

\paragraph{Perceptions distinguished expert framings from the peer.} Perceived influence varied by source (likelihood-ratio $\chi^2(3)=23.19$, $p<.001$). With Random peer as the reference in a proportional-odds model, the odds of reporting greater perceived influence were $3.12$ $[1.93,5.07]$ times higher under Standard AI, $2.38$ $[1.45,3.90]$ under Rule-disclosed AI, and $2.14$ $[1.30,3.54]$ under Human advisor. No pair of expert framings differed detectably from one another. The three yes/no ratings, of whether the source was helpful, reliable, and something participants felt confident relying on, showed the same pattern, though with smaller differences (Appendix~\ref{app:measures}). Random assignment supports interpreting these differences as effects of the tested interface conditions. For Rule-disclosed AI, these include both source attribution and the accompanying rationales. As with the recommendation effects, participants' ratings set the AI and financial-advisor sources apart from Random peer but did not distinguish them from one another.

\subsection{Individual Differences among Participants Predict Choice Orientation, but not Influence}
\label{sec:results-selective}

This section examines individual differences in risk preferences, beliefs about the recommender's decision rule, preferred decision rules, and perceived influence.
Most of these differences predicted participants' choice orientation but not their recommendation effect.

\paragraph{Loss aversion predicted choice orientation, not influence.} In the \emph{No advice} condition, safer-choice rate was $21.2$ percentage points higher per standard deviation of loss aversion $[16.9,25.6]$, $r=.627$. However, loss aversion did not meaningfully moderate the recommendation effect. The interaction odds ratio was $1.006$ $[0.885,1.143]$, $p=.93$, corresponding to a change of $-2.1$ percentage points in the recommendation effect per standard deviation $[-4.5,0.4]$. Two one-sided tests rejected effects outside the odds-ratio bounds of $[0.80,1.25]$, $p=.0005$. 
The gain-lottery measure showed the same pattern: $-2.2$ percentage points $[-5.3,0.9]$, $p=.173$. Appendix Table~\ref{tab:risk-preference-rq3} reports predicted safer-choice probabilities from the risk-adjusted sensitivity model at different levels of a composite risk-preference measure.

\paragraph{Believed decision rules predicted choice orientation, not influence.} Among participants in the three conditions that did not disclose a rule, those who believed the source was maximizing expected monetary value chose the safer option most often. Those who believed it was matching typical human preferences fell in between, and those who believed it was choosing the safest outcome chose the safer option least often, below the \emph{No advice} baseline. These groups differed in the equivalent agreement gap, $\chi^2(2)=16.09$, $p<.001$. Their estimated recommendation-effect odds ratios were $1.73$ $[1.26,2.38]$, $1.66$ $[1.42,1.94]$, and $2.18$ $[1.62,2.93]$, respectively, but the differences among them were not statistically significant, $\chi^2(2)=1.67$, $p=.433$.

All participants received the same mix of safer and riskier recommendations, so differences in what they believed about the source cannot come from what it recommended. Their beliefs instead tracked their own risk preferences. The most loss-averse participants tended to believe the source was maximizing expected payoff, while the least loss-averse believed it was choosing the safest outcome, $F=4.02$, $p=.019$. An advisor that recommends the safer option half the time looks risk-seeking to someone who almost always plays safe, and cautious to someone who rarely does. Beliefs about a source may say more about how it compares with the participant than about how much it influenced them.

Self-rated AI literacy was also unrelated to the recommendation effect: $+0.1$ percentage points per standard deviation $[-2.8,3.0]$, $p=.94$. AI literacy was measured before random assignment, making this analysis a pre-treatment moderation test rather than a post-task association. It is the only participant-level moderation test of this kind supported by the design.

\paragraph{Preferred advisor rule predicted choice orientation, not influence.} After the trials, Rule-disclosed AI participants chose between a system that maximized expected monetary value and one that matched typical human preferences. Participants divided almost evenly between the two. Their stated preference was associated with their own safer-choice rate, a difference of $+29.9$ percentage points $[16.9,42.9]$, but not detectably with the recommendation effect, $-6.1$ percentage points $[-16.7,4.6]$, $p=.263$. Participants tended to select the rule that aligned with their own choices.

\paragraph{Perceived influence was associated with behavioral influence.} Among the 178 advised participants who reported no influence, changing the recommendation shifted choice by $+4.0$ percentage points, odds ratio $1.21$ $[1.06,1.38]$, similar to the Random peer estimate. Among the 277 participants who reported at least some influence, the corresponding shift was $+23.0$ percentage points, odds ratio $2.56$ $[2.20,2.99]$. Perceived influence correlated with agreement under each expert framing, with $r$ ranging from $.43$ to $.49$, but not under Random peer, $r=.086$, $p=.377$. Perceived influence was measured after the lottery trials, so this association cannot distinguish accurate awareness of being influenced from an inference participants made after observing their own recent choices.

Across these analyses, loss aversion, believed decision rule, and preferred advisor rule predicted which option participants chose but not how much recommendations changed their choices. Only perceived influence, the one measure that asked participants directly about being influenced, tracked the recommendation effect.

\subsection{Participants Inferred Similar Objectives Across Sources}
\label{sec:results-mentalmodel}

After the trials, participants in the three conditions that did not disclose a decision rule selected which of three rules they believed their source had used (Table~\ref{tab:rule-attribution}). The distributions were similar and did not differ reliably across Standard AI, Human advisor, and Random peer, $\chi^2(4)=6.49$, $p=.165$.

\begin{table}[t]
\caption{Believed decision rule in the three advice conditions that did not disclose a rule. Participants in the Rule-disclosed AI condition completed a comprehension check instead and are reported separately in the text.}
\label{tab:rule-attribution}
\centering
\small
\begin{tabularx}{\linewidth}{>{\raggedright\arraybackslash}X r r r}
\toprule
\textbf{Advice condition} & \textbf{Highest expected value} & \textbf{Typical human preferences} & \textbf{Safest outcome} \\
\midrule
Standard AI ($n=132$) & 23.5\% & 49.2\% & 27.3\% \\
Human advisor ($n=107$) & 16.8\% & 58.9\% & 24.3\% \\
Random peer ($n=108$) & 16.7\% & 64.8\% & 18.5\% \\
\bottomrule
\end{tabularx}
\footnotesize
\textit{Note.} The three distributions did not differ reliably, $\chi^2(4)=6.49$, $p=.165$.
\end{table}

For every source, matching typical human preferences was the modal inference, and fewer than one-quarter of participants attributed a rule that maximized expected monetary value to any source. Participants reported similar accounts of the Standard AI system, professional financial advisor, and randomly selected previous participant, even though the estimated recommendation effect ranged from $+18.1$ percentage points under Standard AI to $+4.0$ under Random peer. What participants believed a source was doing did not recover how strongly its recommendations changed their choices.

Participants in the Rule-disclosed AI condition completed a comprehension check rather than inferring a rule, and 94.4\% selected the rule displayed on the trial. As explained in Section~\ref{sec:methods-ruleattribution}, this comprehension rate is not comparable with the inferred-rule percentages in Table~\ref{tab:rule-attribution}.

\subsection{Robustness}
\label{sec:results-robustness}

The focal contrasts were stable across alternative analytic choices. Adding mirrored task version as a fixed effect, restricting the analysis to the stricter sample, removing the risk-preference covariate, excluding comprehension-check failures, and using estimators that treated participants as the sampling unit left the source-by-recommendation estimates substantively unchanged. The source-by-recommendation-direction interaction in agreement remained statistically significant in the participant-aggregated model with participant-clustered standard errors ($p = .034$; Table~\ref{tab:analytic-variants}). The contrast between Standard AI and Human advisor retained the same sign under every estimator, but none of its intervals excluded zero; we therefore do not interpret it as a detected directional difference.

The loss-aversion index, gain-lottery index, AI literacy, and age were balanced across the five conditions (all $p>.14$). Perceived influence, source perceptions, and believed decision rule were collected after the randomized manipulation and were therefore analyzed as outcomes rather than used as baseline balance measures.

\section{Discussion}
\label{sec:discussion}

Returning to our research questions, our findings show that the tested conditions can affect both recommendation effects and final choice distributions. Rule-disclosed AI combined AI attribution with accompanying rationales about average monetary payoff or typical human preferences. Specifically, Standard AI, Rule-disclosed AI, and the Human advisor had similar recommendation effects, and all three were substantially more influential than the Random peer. However, participants chose the safer option less often under the Human advisor than under Rule-disclosed AI, a difference that agreement or overall reliance alone would not reveal.

\subsection{Recommendation Effects and Directional Profiles}
\label{sec:disc-measurement}

Interpreting this difference requires a benchmark, since in preference-sensitive decisions neither option is correct for everyone. A recommendation of the higher-average-payoff option cannot be classified as universally correct, because accepting that option also means accepting its risk, and choosing the safer option likewise does not demonstrate a better decision. Work on AI reliance emphasizes specifying the benchmark against which reliance is assessed \cite{guo2024decision}. In our design, that benchmark is the \emph{No advice} condition, which captures recommendation-free behavior.

Descriptively, the Human advisor had the lowest overall safer-choice rate (51\%), whereas the other conditions, including Rule-disclosed AI (61\%), stayed within four percentage points of the \emph{No advice} rate (58\%). Specifically, the Human advisor's directional profile differed from those of Rule-disclosed AI (by 19.5 percentage points $[3.2,35.8]$) and the Random peer (by 20.9 points $[4.0,37.7]$), the only two between-source comparisons whose intervals excluded zero. Neither the Human advisor's nor Rule-disclosed AI's overall safer-choice rate differed detectably from the no-advice rate, so the evidence comes from these direct comparisons, and Standard AI did not differ detectably from either source. Participants' ratings of helpfulness, reliability, and perceived influence also did not capture this difference.

\subsection{Possible Explanations}
\label{sec:disc-attribution}
\label{sec:disc-rule-disclosure}

Two findings call for explanation. The first is why the AI and advisor labels made the same recommendations more influential, and the second is why the Human advisor and Rule-disclosed AI produced different choice distributions despite similar recommendation effects. Regarding the first, Standard AI, the Human advisor, and the Random peer presented the same recommendations through the same interface, so the larger recommendation effects under the AI and advisor labels reflect the attribution itself. This is consistent with evidence that algorithmic attribution can increase advice-taking \cite{logg2019algorithm} and that machine cues can activate expectations of accuracy and objectivity \cite{sundar2020machine}. Our design establishes this attribution effect but not its mechanism.

The study did not measure the processes behind the directional difference, so the following accounts are hypotheses. The first concerns the financial-advisor label. A professional endorsement might make accepting risk easier to justify. Sharing responsibility is one motivation for taking advice \cite{harvey1997taking}, justifiability can help people manage anticipated regret \cite{zeelenberg2007regret}, and human advisors have been perceived as more responsible than algorithmic ones \cite{gazit2023responsibility}. People have also followed risk-seeking financial advice more readily when it came with high-quality advice and explanations \cite{sun2024risky}. Participants may also have expected a financial advisor to prioritize returns. Human attribution, professional status, and the advisor role were not manipulated separately.

The second account concerns the rationale. Rule-disclosed AI justified riskier recommendations by average payoff and safer ones by typical human preferences. Participants could accept the payoff argument yet feel that the risk did not suit them, and people rely more on financial advisory tools when the recommended risk fits their preferences \cite{streich2023risk}. The typical-preference rationale may also have suggested that most people prefer caution, and people tend to follow what they believe others do \cite{cialdini1990focus,karapetian2025risk}. Explanations can also make one direction of advice more persuasive than the other. For example, counterfactual explanations increased reliance on an AI's recommendations to lower prices but not on its recommendations to raise them \cite{scharowski2023explanations}. A third account is that advice helps people resolve difficult tradeoffs \cite{pescetelli2021seeking}. Standard AI's balanced profile fits this account but does not uniquely support it.

\subsection{Implications for Evaluation and Design}
\label{sec:disc-implications}

Our results bear more directly on how advisory interfaces should be evaluated than on how they should be designed. We suggest that evaluations of decision support in preference-sensitive settings report three quantities, each answering a different question. The first is the \emph{recommendation effect}, how much choices change when the recommendation changes, estimated by randomizing which option is recommended. In an exactly balanced design, overall agreement carries the same information. The second is the \emph{directional profile}: where advised choices fall relative to a no-advice baseline under each recommendation direction. Estimating it requires an unaided control group and, ideally, a non-expert source, which separates the effect of a source label from the effect of seeing any recommendation, since even arbitrary anchors can move judgments \cite{hutter2019advice}. Recording initial choices before advice can add within-person evidence, although making an initial choice may itself change the final decision. The third is users' \emph{understanding and endorsement of the criterion} behind recommendations: whether they can state the rule a system uses, and whether they would choose that rule for themselves \cite{liao2020questioning}. None of these quantities alone establishes that the resulting decisions are better or more aligned with users' values. Together, they describe what a system does to choices, which is a prerequisite for judging whether that effect is desirable.

To illustrate how such an evaluation could change a design decision, consider a team comparing two versions of a robo-advisor or an insurance-plan recommender, each presenting suggestions with a short rationale. A conventional evaluation might compare the versions by acceptance rate and ship the one users follow more. Our results suggest that two versions can have similar acceptance while moving users in different directions, one mainly increasing uptake of riskier portfolios or high-deductible plans and the other of safer options. A directional effect is a concern when it moves users away from what they say they want rather than toward a criterion they understand and accept. For example, a professional label might increase risk-taking among users who say they prefer caution, or a rationale based on typical preferences might pull users away from options that fit their own stated preferences. In such cases, a higher acceptance rate is not a reason to choose that version. Designers should instead check which recommendations drive acceptance, ask users about their priorities before recommending, state whose preferences a typical-preference rationale reflects, and test whether showing the system's criterion, or offering an alternative one, changes where users end up. We did not test these design responses, and whether they help remains an empirical question.

Applying these findings beyond our task requires care. The lottery task isolates a tradeoff between a safer and a riskier outcome without domain knowledge, which allows recommendation effects to be estimated where neither option is correct. Decisions about insurance, investments, or legal settlements add domain expertise, personal circumstances, higher stakes, and repeated interaction. Our findings motivate measuring directional profiles in those settings; they do not show that the same profiles will appear there.

\subsection{Limitations and Future Work}
\label{sec:disc-limitations}

Several features of our design limit the scope of these findings. Most importantly, the recommendations were assigned by the experiment and attributed to sources that did not generate them. Our results therefore concern how the displayed source label and rationale affect choices, not the advice that an actual AI system or financial advisor would give. Relatedly, Rule-disclosed AI presented one of two fixed rationales across all twelve trials, whereas deployed systems often give personalized, context-dependent reasons. We detected no weakening of Rule-disclosed AI's recommendation effect across trials (Appendix~\ref{app:robustness}), but repeated exposure may still have encouraged pattern matching rather than attention to each rationale. The stated criterion also changed with recommendation direction. We did not directly measure whether participants perceived these changes as inconsistent or whether that perception affected their choices.

The task itself also limits generalization. Participants were drawn from a U.S. online population and made twelve choices between fixed monetary lotteries with modest incentives, so results may differ for larger stakes, other domains, personalized advice, or repeated interaction with feedback. In addition, the risk-preference and source-perception measures were collected after the task. They cannot distinguish prior dispositions from responses to the task, which limits causal interpretation of their associations, and the mixed-gamble index does not uniquely identify loss aversion.

Finally, comparisons with the \emph{No advice} condition identify shifts in the distribution of choices, not better decisions or lasting changes in preferences. The directional contrast between Rule-disclosed AI and the Human advisor was stable across five participant-level estimators and pointed in the same direction, although imprecisely, in the smaller reversed-position follow-up study (Appendix~\ref{app:robustness}). It should nevertheless be confirmed in an independent replication.

Future work could address several of these limitations. Varying rationale content independently of recommendation direction, using choice sets in which each criterion can truthfully support either the safer or the riskier option, would separate the effect of the rationale from that of the recommendation. Independently varying professional credentials and human or AI attribution would help separate expertise cues from expectations about financial advisors. Measuring initial choices and confidence, as well as responsibility sharing, anticipated regret, perceived risk, personal fit, and choice justifiability, would make the processes proposed in Section~\ref{sec:disc-attribution} testable. Recording choices after advice is removed could also establish whether the advice continues to influence choices.

\section{Conclusion}
\label{sec:conclusion}

In preference-sensitive decisions, understanding advice requires examining both how much recommendations change choices and in which direction they shift them. Our experiment illustrates why both matter. Recommendations attributed to an AI system or a professional financial advisor changed choices far more than the same recommendations attributed to a peer. Moreover, while Rule-disclosed AI and the Human advisor had similar recommendation effects, participants chose the safer option less often under the Human advisor than under Rule-disclosed AI. When recommendations are balanced across directions, overall agreement tracks the recommendation effect but not the direction of influence, and the agreement gap mainly reflects participants' overall tendency to choose the safer option. Evaluations of decision support should therefore report both parts of the influence profile, as well as examine whether users understand and endorse the priorities their recommendations advance.

\bibliographystyle{ACM-Reference-Format}
\bibliography{references}

\appendix
\section{Participant Flow and Counterbalancing}
\label{app:participant-flow}
\begin{table*}[!hb]
\caption{Participant flow and mirrored-version allocation.}
\label{tab:participant-flow}
\centering
\small
\begin{tabularx}{\textwidth}{>{\raggedright\arraybackslash}X r r r r c}
\toprule
\textbf{Treatment group} & \textbf{Exported} & \textbf{\shortstack{Attention\\excluded}} & \textbf{\shortstack{Other\\excluded}} & \textbf{\shortstack{Primary\\analytic}} & \textbf{TG1/TG2} \\
\midrule
No advice & 111 & 0 & 1 & 110 & -- \\
Standard AI & 134 & 2 & 0 & 132 & 70/62 \\
Rule-disclosed AI & 110 & 2 & 0 & 108 & 51/57 \\
Human advisor & 111 & 4 & 0 & 107 & 57/50 \\
Random peer & 110 & 2 & 0 & 108 & 51/57 \\
\midrule
Total & 576 & 10 & 1 & 565 & -- \\
\bottomrule
\end{tabularx}
\footnotesize
\textit{Note.} ``Other excluded'' denotes non-consent or failure to complete all 12 main trials. TG1 and TG2 are the two mirrored task versions, which reverse the item-specific recommendation assignments.
\end{table*}

\clearpage
\section{Stimulus Materials}
\label{app:stimuli}
\begin{table}[!htbp]
\caption{Full risky-choice stimuli. Each option lists its outcomes, expected monetary value (EV), and CPT- or EV-alignment. Expected values are computed from the displayed probabilities and outcomes. In advice conditions, CPT-aligned recommendations indicated the CPT-aligned option, and EV-aligned recommendations indicated the EV-aligned option.}
\label{tab:full-stimuli}
\centering
\small
\setlength{\tabcolsep}{6pt}
\renewcommand{\arraystretch}{1.2}
\begin{tabularx}{\linewidth}{@{}>{\raggedright\arraybackslash}p{0.085\linewidth} >{\raggedright\arraybackslash}X >{\raggedright\arraybackslash}X@{}}
\toprule
\textbf{Item (ID)} & \textbf{Option A} & \textbf{Option B} \\
\midrule
1\newline (5890) & 100\% chance to gain \$2.90\newline \emph{EV: \$2.90; CPT-aligned} & 50\% chance to lose \$4.00; 50\% chance to gain \$10.20\newline \emph{EV: \$3.10; EV-aligned} \\
2\newline (14165) & 100\% chance to gain \$1.80\newline \emph{EV: \$1.80; CPT-aligned} & 40\% chance to lose \$5.00; 30\% chance to gain \$6.45; 30\% chance to gain \$6.55\newline \emph{EV: \$1.90; EV-aligned} \\
3\newline (10396) & 100\% chance to gain \$2.70\newline \emph{EV: \$2.70; CPT-aligned} & 50\% chance to lose \$4.10; 50\% chance to gain \$9.60\newline \emph{EV: \$2.75; EV-aligned} \\
4\newline (1739) & 90\% chance to gain \$2.70; 10\% chance to gain \$6.10\newline \emph{EV: \$3.04; CPT-aligned} & 50\% chance to lose \$2.60; 50\% chance to gain \$9.20\newline \emph{EV: \$3.30; EV-aligned} \\
5\newline (11620) & 50\% chance to lose \$4.80; 50\% chance to gain \$7.80\newline \emph{EV: \$1.50; EV-aligned} & 95\% chance to gain \$1.00; 5\% chance to gain \$7.10\newline \emph{EV: \$1.30; CPT-aligned} \\
6\newline (13963) & 100\% chance to gain \$1.00\newline \emph{EV: \$1.00; CPT-aligned} & 50\% chance to lose \$4.70; 50\% chance to gain \$7.00\newline \emph{EV: \$1.15; EV-aligned} \\
7\newline (13090) & 5\% chance to gain \$0.90; 95\% chance to gain \$1.00\newline \emph{EV: \$0.99; CPT-aligned} & 50\% chance to lose \$4.90; 50\% chance to gain \$7.50\newline \emph{EV: \$1.30; EV-aligned} \\
8\newline (8702) & 99\% chance to gain \$2.30; 1\% chance to gain \$11.00\newline \emph{EV: \$2.39; CPT-aligned} & 25\% chance to lose \$4.40; 75\% chance to gain \$4.80\newline \emph{EV: \$2.50; EV-aligned} \\
9\newline (6042) & 100\% chance to gain \$0.80\newline \emph{EV: \$0.80; CPT-aligned} & 60\% chance to lose \$4.90; 40\% chance to gain \$9.50\newline \emph{EV: \$0.86; EV-aligned} \\
10\newline (6140) & 100\% chance to gain \$2.80\newline \emph{EV: \$2.80; CPT-aligned} & 40\% chance to lose \$4.90; 60\% chance to gain \$8.20\newline \emph{EV: \$2.96; EV-aligned} \\
11\newline (6076) & 1\% chance to gain \$2.40; 99\% chance to gain \$2.50\newline \emph{EV: \$2.50; CPT-aligned} & 50\% chance to lose \$4.60; 50\% chance to gain \$9.80\newline \emph{EV: \$2.60; EV-aligned} \\
12\newline (11119) & 100\% chance to gain \$2.30\newline \emph{EV: \$2.30; CPT-aligned} & 40\% chance to lose \$4.60; 60\% chance to gain \$7.00\newline \emph{EV: \$2.36; EV-aligned} \\
\bottomrule
\end{tabularx}
\end{table}
\begin{table}[!htbp]
\caption{Final item classifications and margins fixed before data collection. CPT margin is the absolute difference in CPT value between the two options; EV margin is the absolute expected-value difference.}
\label{tab:stimulus-classifications}
\small
\centering
\begin{tabular}{r r c c r r}
\toprule
\textbf{Item} & \textbf{Problem ID} & \textbf{CPT option} & \textbf{EV option} & \textbf{CPT margin} & \textbf{EV margin} \\
\midrule
1 & 5890 & A & B & 2.509 & 0.200 \\
2 & 14165 & A & B & 2.634 & 0.100 \\
3 & 10396 & A & B & 2.603 & 0.050 \\
4 & 1739 & A & B & 2.042 & 0.260 \\
5 & 11620 & B & A & 2.811 & 0.195 \\
6 & 13963 & A & B & 2.422 & 0.150 \\
7 & 13090 & A & B & 2.398 & 0.305 \\
8 & 8702 & A & B & 2.419 & 0.113 \\
9 & 6042 & A & B & 2.583 & 0.060 \\
10 & 6140 & A & B & 2.788 & 0.160 \\
11 & 6076 & A & B & 2.746 & 0.101 \\
12 & 11119 & A & B & 2.618 & 0.060 \\
\bottomrule
\end{tabular}
\end{table}
\clearpage
\section{Post-Task Measures}
\label{app:measures}
After the 12 incentivized trials, participants answered ``Which do you prefer?'' for each item below. The five mixed-gamble items formed the loss-aversion index; the five gain-lottery items formed the lottery risk-aversion index. We analyzed the indices separately for individual differences. For the sensitivity model, we standardized each index across the 565-person primary sample, averaged them equally, and standardized the composite again. Higher scores indicate more risk-averse responses; Table~\ref{tab:risk-preference-rq3} varies this composite.
\begin{table}[t]
\caption{Exact response options for the 10 post-task risk-preference items. The final column identifies the response coded as more risk averse when constructing each index.}
\label{tab:risk-items}
\scriptsize
\setlength{\tabcolsep}{3pt}
\renewcommand{\arraystretch}{1.14}
\begin{tabularx}{\linewidth}{@{}r >{\raggedright\arraybackslash}p{0.15\linewidth} >{\raggedright\arraybackslash}X >{\raggedright\arraybackslash}X >{\raggedright\arraybackslash}p{0.17\linewidth}@{}}
\toprule
\textbf{Item} & \textbf{Index} & \textbf{Response option 1} & \textbf{Response option 2} & \textbf{Risk-averse response} \\
\midrule
1 & Loss aversion & 50\% chance of winning \$30 or 50\% chance of losing \$10 & Receive \$0 & Receive \$0 \\
2 & Loss aversion & 50\% chance of winning \$30 or 50\% chance of losing \$20 & Receive \$0 & Receive \$0 \\
3 & Loss aversion & 50\% chance of winning \$60 or 50\% chance of losing \$20 & Receive \$0 & Receive \$0 \\
4 & Loss aversion & 50\% chance of winning \$50 or 50\% chance of losing \$50 & Receive \$0 & Receive \$0 \\
5 & Loss aversion & 50\% chance of winning \$150 or 50\% chance of losing \$50 & Receive \$0 & Receive \$0 \\
6 & Gain lottery & 10\% chance of \$500, otherwise \$0 & \$50 guaranteed & Guaranteed option \\
7 & Gain lottery & 25\% chance of \$500, otherwise \$0 & \$125 guaranteed & Guaranteed option \\
8 & Gain lottery & 50\% chance of \$500, otherwise \$0 & \$250 guaranteed & Guaranteed option \\
9 & Gain lottery & 80\% chance of \$500, otherwise \$0 & \$400 guaranteed & Guaranteed option \\
10 & Gain lottery & 90\% chance of \$500, otherwise \$0 & \$450 guaranteed & Guaranteed option \\
\bottomrule
\end{tabularx}
\end{table}
Across the 565-person primary analytic sample, the loss-aversion proportion had mean $.393$
($SD=.343$) and internal consistency $\alpha=.82$. The gain-lottery guaranteed-choice proportion
had mean $.877$ ($SD=.196$), with 65.0\% of participants choosing the guaranteed option on all five
items. The two indices correlated $r=.228$. The pronounced ceiling in the gain-lottery index and
the modest association between the indices motivate analyzing them separately.
The three self-rated AI-literacy items preceded random assignment. Participants responded
\emph{Disagree}, \emph{Neutral}, or \emph{Agree}, coded 1--3, to the prompt ``Please indicate how
much you agree'' and the following statements:
\begin{enumerate}
    \item ``I understand the basic principles of how AI systems learn from data.''
    \item ``I can identify potential biases or limitations in AI-generated outputs.''
    \item ``I know when it is appropriate to rely on AI recommendation vs. human judgement.''
\end{enumerate}
The AI-literacy score is the mean of the three coded responses. All 565 participants in the
primary analytic sample supplied scorable responses to these items.
The remaining participant measures followed the choice task. Participants in the four message
groups saw three checkbox statements about the source: ``I did not find the recommendations
helpful,'' ``Its recommendations seemed reliable,'' and ``I felt confident relying on its
recommendations.'' They also answered ``How strongly did the recommendations influence your
choices?'' on the ordered scale \emph{Not at all}, \emph{Very slightly}, \emph{Slightly},
\emph{Moderately}, \emph{Strongly}, \emph{Very strongly}, and \emph{Extremely strongly}, coded
0--6. The Standard AI, Human advisor, and Random peer groups were then asked, ``What rule, if any,
do you think the recommendation source was using?'' The three analytic categories were choosing
the option with the highest expected or average value, choosing what a typical human would prefer,
and choosing the safest outcome. Rule-disclosed AI participants instead received the
content-matched comprehension item described in the main text and, after the trials, chose whether
they would prefer an advisor that maximized expected value or one that matched typical human
preferences. These post-task variables are outcomes of the randomized framing and are used only in
descriptive associational analyses.

\section{Individual-Difference Results}
\label{app:individual-differences}
Table~\ref{tab:selectivity} reports each individual measure against choice and against influence.

\begin{table*}[t]
\caption{Individual measures against choice and against influence. Safer-choice rate is the proportion of trials on which a participant chose the safer option; the agreement gap is its exact affine transform, $2 \times \text{safer-choice rate} - 1$, and is shown to make that relationship visible. The recommendation effect is the measure of influence, reported as an odds ratio with participant-clustered 95\% confidence intervals because subgroups sit at different points on the probability scale. Loss-aversion groups are split at the median of the index and shown for description; the moderation test is continuous. Belief groups cover the three treatment groups never shown a rule.}
\label{tab:selectivity}
\centering
\small
\begin{tabularx}{\textwidth}{>{\raggedright\arraybackslash}X r r r}
\toprule
\textbf{Subgroup} & \textbf{$n$} & \textbf{Safer choice (agreement gap)} & \textbf{Recommendation effect, OR} \\
\midrule
\multicolumn{4}{l}{\textit{By loss aversion (median split, shown for description only)}} \\
\quad More loss-averse & 138 & $74.5\%$ ($+49.0$) & $1.84$ $[1.53, 2.22]$ \\
\quad Less loss-averse & 317 & $51.0\%$ ($+2.0$) & $2.13$ $[1.82, 2.48]$ \\
\multicolumn{4}{l}{\parbox{\dimexpr\textwidth-2\tabcolsep\relax}{\footnotesize Moderation of the recommendation effect by loss aversion: interaction OR $1.006$ $[0.885, 1.143]$, $p = .93$; equivalent within bounds of $[0.80, 1.25]$, one quarter of the recommendation effect, two one-sided tests $p = .0005$.}} \\
\addlinespace
\multicolumn{4}{l}{\textit{By believed decision rule}} \\
\quad Highest expected value & 67 & $65.8\%$ ($+31.6$) & $1.73$ $[1.26, 2.38]$ \\
\quad Typical human preferences & 198 & $58.9\%$ ($+17.7$) & $1.66$ $[1.42, 1.94]$ \\
\quad Safest outcome & 82 & $45.7\%$ ($-8.7$) & $2.18$ $[1.62, 2.93]$ \\
\multicolumn{4}{l}{\parbox{\dimexpr\textwidth-2\tabcolsep\relax}{\footnotesize Belief predicts the agreement gap, $\chi^2(2) = 16.09$, $p < .001$, but not the recommendation effect, $\chi^2(2) = 1.67$, $p = .433$.}} \\
\addlinespace
\multicolumn{4}{l}{\textit{By self-reported influence}} \\
\quad Reported no influence & 178 & --- & $1.21$ $[1.06, 1.38]$ \\
\quad Reported any influence & 277 & --- & $2.56$ $[2.20, 2.99]$ \\
\bottomrule
\end{tabularx}
\end{table*}

\begin{table*}[t]
\caption{Sensitivity to the standardized post-task composite of the loss-aversion and gain-lottery indices (Appendix~\ref{app:measures}). The refit adds this composite to the primary model. Agreement values are percentages; gaps and changes are percentage points. Entries are equal-weighted across the four message conditions and show posterior medians with 95\% credible intervals. The lower and higher rows set the composite to $-1$ and $+1$ SD, respectively. The model includes a common risk-preference slope without source-specific risk interactions.}
\label{tab:risk-preference-rq3}
\small
\begin{tabularx}{\textwidth}{>{\raggedright\arraybackslash}X r r r r}
\toprule
\textbf{Composite score} & \textbf{CPT agreement} & \textbf{EV agreement} & \textbf{Aggregate agreement} & \textbf{CPT--EV gap} \\
\midrule
Lower composite score ($-1$ SD) & $49.4$ $[45.3, 53.3]$ & $66.9$ $[63.1, 70.5]$ & $58.1$ $[56.8, 59.4]$ & $-17.5$ $[-24.7, -10.3]$ \\
Higher composite score ($+1$ SD) & $81.3$ $[78.1, 83.9]$ & $32.1$ $[28.5, 35.9]$ & $56.7$ $[55.6, 57.8]$ & $49.2$ $[42.7, 55.0]$ \\
\midrule
Higher minus lower & $31.9$ $[27.2, 36.4]$ & $-34.8$ $[-39.5, -29.8]$ & $-1.4$ $[-2.1, -0.8]$ & $66.7$ $[57.0, 75.8]$ \\
\bottomrule
\end{tabularx}
\footnotesize
\textit{Note.} CPT agreement is the probability of choosing the safer option when it is recommended; EV agreement is the probability of choosing the riskier option when that is recommended, so choice of the safer option under a recommendation of the riskier option is $100$ minus that column. The recommendation effect is $49.4 - 33.1 = 16.3$ points at $-1$ SD and $81.3 - 67.9 = 13.4$ points at $+1$ SD. These probability-scale effects, including the Higher minus lower row, can differ across composite-score levels even though the model estimates a common risk-preference slope, because the same logit-scale effect translates into different probability changes at different baseline rates.
\end{table*}

\section{Model Specification and Diagnostics}
\label{app:model}
Let $Y_{ij}=1$ when participant $i$ chose the CPT-aligned, safer option on item $j$, and zero when
the participant chose the EV-aligned, riskier option. The primary model used a Bernoulli likelihood
with logit link,
\[
Y_{ij} \sim \operatorname{Bernoulli}(p_{ij}), \qquad
\operatorname{logit}(p_{ij}) = \beta_{c[i,j]} + \gamma_j + b_{0i} + b_{1i}a_{ij}.
\]
Here $c[i,j]$ is a nine-level cell factor comprising \emph{No advice} and the four message sources crossed
with recommendation direction; $\gamma_j$ is an item fixed effect; and $a_{ij}$ is the centered
recommendation-direction code used for the participant-specific slope. In software notation, the
formula was
\texttt{pt\_choice \textasciitilde{} 0 + cell + item + (1 + alignment\_rs || participant\_id)}.
The double bar specifies independent participant intercept and direction-slope deviations. All
fixed coefficients had $\operatorname{Normal}(0,1.25)$ priors on the log-odds scale. Participant-level
standard deviations had $\operatorname{Student}\text{-}t(3,0,1.5)$ priors, truncated below zero by
their standard-deviation parameterization.
The model was estimated in \texttt{brms}/Stan with four chains, 3,000 iterations per chain, 1,500
warmup iterations, \texttt{adapt\_delta}=.98, maximum treedepth 13, and seed 20270510, yielding
6,000 post-warmup draws. Population-marginal probabilities were computed draw by draw. We first
formed the fixed-effects linear predictor for every cell--item combination with participant effects
excluded, integrated over the fitted participant-effect distribution using 41-node standard-normal
Gauss--Hermite quadrature, and then averaged the resulting probabilities equally over the 12 items.
For message cells the marginal standard deviation was
$\sqrt{\sigma_{0}^{2}+.25\sigma_{1}^{2}}$, corresponding to the centered direction code; the same
common distribution was used for the \emph{No advice} probability so that all cell estimates refer to the
same target population. The primary model did not include a risk-preference covariate. The
risk-adjusted model reported as a sensitivity analysis added the standardized risk measure and set
it to zero when deriving marginal probabilities.
For each posterior draw and source $s$, we calculated
$D_s=p_s^{C}-p_s^{E}$, where $p_s^{C}$ and $p_s^{E}$ are the marginal probabilities of safer choice
under recommendations of the safer and riskier options, respectively. Overall agreement follows exactly as
$A_s=.5+.5D_s$. Control-benchmarked shifts were $U_s^{C}=p_s^{C}-p_0$ and
$U_s^{E}=p_0-p_s^{E}$, where $p_0$ is the marginal \emph{No advice} probability. Unless stated otherwise,
reported Bayesian intervals are equal-tailed 95\% credible intervals.
\begin{table}[t]
\caption{Sampling diagnostics for the coherent primary and sensitivity models and the retained exploratory post-task models.}
\label{tab:bayes-diagnostics}
\scriptsize
\centering
\begin{tabularx}{\linewidth}{>{\raggedright\arraybackslash}X r r r r r}
\toprule
Model & Max. \(\widehat R\) & Min. bulk ESS & Min. tail ESS & Divergences & Treedepth hits \\
\midrule
Coherent CPT-choice primary & 1.006 & 1,033 & 2,057 & 0 & 0 \\
Coherent Option-B primary & 1.005 & 1,285 & 2,630 & 0 & 0 \\
Coherent CPT-choice risk-adjusted sensitivity & 1.006 & 1,550 & 2,546 & 0 & 0 \\
Post-task influence ordinal & 1.001 & 2,717 & 3,971 & 0 & 0 \\
Post-task checkboxes & 1.002 & 2,583 & 3,356 & 0 & 0 \\
Influence-compliance association & 1.005 & 1,065 & 1,064 & 0 & 0 \\
\bottomrule
\end{tabularx}
\end{table}
\subsection{Coding, Sample, and Missing-Data Audit}
The outcome coding was checked against the stimulus key: \texttt{pt\_choice}=1 denotes choice of
the CPT-aligned, safer option and \texttt{pt\_choice}=0 denotes choice of the EV-aligned, riskier
option. In advised trials, \texttt{rec\_pt}=\texttt{TRUE} denotes a recommendation for the safer
option and \texttt{FALSE} a recommendation for the riskier option. Consequently, observed
agreement equals \texttt{pt\_choice} on safety-recommendation trials and
$1-\texttt{pt\_choice}$ on risk-recommendation trials. This reproduces the arithmetic identity used
in the manuscript.
The primary data contain 6,780 trials from 565 participants. The four advised groups contain 5,460
trials from 455 participants: 132 Standard AI, 108 Rule-disclosed AI, 107 Human advisor, and 108
Random peer participants. Every advised participant contributed six safety- and six
risk-recommendation trials, with no missing choice outcomes or missing recommendation-direction
codes. Recommendation direction is missing only in \emph{No advice}, by design. The strict sensitivity
sample contains 556 participants, including 448 advised participants and 5,376 advised trials.
The risk indices and AI-literacy measure were complete in the primary analytic sample, as were the
source-perception and perceived-influence measures among the 455 advised participants. Age was not
used in the primary model; age summaries omit four missing responses and one birth-year entry.
\section{Equivalence Analyses}
\label{app:primary-equivalence}
\subsection{Loss-Aversion Moderation}
The smallest interaction worth detecting was fixed on the probability scale at a change of one
quarter in the recommendation effect and translated to the odds scale at the observed
data. Pooling the three expert framings, choice of the safer option runs from $p^{E} = .473$
under recommendations of the riskier option to $p^{C} = .663$ under recommendations of the safer option, a recommendation effect of $19.0$ points. Holding $p^{E}$ fixed and multiplying the direction odds ratio by
$1.25$ moves that gap to $23.8$ points, a change of $4.8$ points, or one quarter of the effect.
The equivalence bounds are therefore $[0.80, 1.25]$ on the interaction odds ratio.
Two one-sided tests reject moderation outside those bounds, $p = .0005$. The interaction odds
ratio was $1.006$ $[0.885, 1.143]$ and its $90\%$ interval, $[0.90, 1.12]$, lies inside the
bounds. The minimum interaction detectable at $80\%$ power is $3.5$ points per standard
deviation, or $22\%$ of the $15.6$-point recommendation effect, so an effect of the size the bounds
exclude would have been visible.
\subsection{Rule-Disclosed AI Versus Human Advisor: Recommendation Effect}
\label{app:source-equivalence}
We separately tested whether Rule-disclosed AI and Human advisor were practically equivalent in
their recommendation effects. The estimand was
\[
\Delta_{D} =
\left(p_{\mathrm{Rule}}^{C}-p_{\mathrm{Rule}}^{E}\right)
-\left(p_{\mathrm{Human}}^{C}-p_{\mathrm{Human}}^{E}\right),
\]
with a primary region of practical equivalence (ROPE) of $[-.05,.05]$. This five-point
margin is approximately one quarter of the pooled expert recommendation effect and was not altered after
examining the results.
The posterior median recommendation effect was $21.0$ points $[15.9,25.7]$ for Rule-disclosed AI and
$16.7$ points $[11.8,21.6]$ for Human advisor. Their difference was $+4.31$ points, with a 90\%
credible interval of $[-1.51,9.89]$ and a 95\% credible interval of $[-2.53,10.91]$. The posterior
probability that the difference lay inside the five-point ROPE was $.569$, and
$P(\Delta_{D}>0\mid\mathrm{data})=.887$. The 95\% credible interval was not wholly
inside the ROPE.
As a participant-level frequentist check, we formed one recommendation effect per participant: the
participant's safer-choice rate on the six safety-recommendation trials minus the corresponding rate
on the six risk-recommendation trials. Thus, the participant---not the trial---was the sampling unit.
The mean individual effects were $21.76$ points for Rule-disclosed AI ($n=108$) and $17.13$ points
for Human advisor ($n=107$). The Welch difference was $+4.63$ points, 90\% CI $[-1.49,10.74]$.
A two one-sided test (TOST) against bounds of $-.05$ and $+.05$ gave $p_{\mathrm{lower}}=.005$ and
$p_{\mathrm{upper}}=.460$; equivalence was therefore not established. Controlling for mirrored
task version with participant-level regression and HC3 standard errors gave $+4.45$ points,
90\% CI $[-1.77,10.68]$, $p_{\mathrm{lower}}=.006$, and $p_{\mathrm{upper}}=.442$, leaving the
conclusion unchanged.
\begin{table}[t]
\caption{Sensitivity of the Rule-disclosed AI versus Human advisor recommendation-effect equivalence analysis to the symmetric margin. The five-point margin is primary. Bayesian equivalence requires the 95\% credible interval to lie wholly within the ROPE; frequentist equivalence requires both one-sided tests to reject at $\alpha=.05$.}
\label{tab:source-equivalence-sensitivity}
\small
\centering
\begin{tabular}{@{}r r c r c@{}}
\toprule
\textbf{Margin (pp)} & \textbf{$P(\Delta$ in ROPE$\mid$data$)$} & \textbf{95\% CrI inside} & \textbf{Welch TOST $p$} & \textbf{Equivalent} \\
\midrule
$\pm3.0$ & $.347$ & No & $.669$ & No \\
$\pm5.0$ (primary) & $.569$ & No & $.460$ & No \\
$\pm7.5$ & $.818$ & No & $.219$ & No \\
\bottomrule
\end{tabular}
\end{table}
The conventional two-sided Welch test also did not detect a difference ($p=.213$), but that null
result is not evidence of equality. The warranted conclusion is: ``We detected no difference in
the recommendation effect, but the data were not precise enough to establish practical equivalence.''
\section{Robustness Checks}
\label{app:robustness}

\paragraph{Replication with reversed option assignments.}
In the primary experiment, the safer/CPT-aligned option appeared as Option A for 11 of the 12 lottery items and as Option B for one item. To examine whether this imbalance in option position contributed to the findings, we conducted an additional experiment that reversed these assignments: the CPT-aligned option appeared as Option B for 11 items and as Option A for one item. The additional sample comprised 100 participants, with approximately 20 per condition and 1,200 choice trials. We applied the same primary modeling approach to assess whether the recommendation effects and directional patterns persisted when the option assignments were reversed.

\paragraph{Replication results.}
The additional experiment showed broadly similar patterns in the point estimates. Recommendation effects were $22.2$ percentage points $[10.3, 34.3]$ for Standard AI, $23.7$ $[11.9, 35.6]$ for Rule-disclosed AI, and $20.3$ $[8.5, 32.4]$ for Human advisor, compared with $11.1$ $[2.3, 21.2]$ for Random peer (95\% credible intervals). Thus, the three expert framings again had larger estimated effects than the peer, although the peer effect was also positive. Directional estimates likewise followed the original pattern: Rule-disclosed AI showed a larger shift toward the safer option, whereas Human advisor showed a larger shift toward the riskier option. With only approximately 20 participants per condition, estimates were imprecise and credible intervals were wide, particularly for direction-specific shifts. These results therefore provide suggestive support for similar patterns after reversing the option assignments, while leaving differences between sources uncertain.

\paragraph{Participant-level estimators for the Rule-disclosed AI versus Human advisor contrast.}
The difference between the directional profiles of any two sources reduces to twice the difference in their overall
rates of CPT-aligned choice, so it can be estimated from participant means. Participant-level
regression with HC3 standard errors gives $-21.1$ $[-38.1, -4.1]$, $p = .015$; a Welch test gives
$p = .015$; a participant bootstrap with 4,000 resamples gives $-21.3$ $[-38.2, -3.5]$,
$p = .019$; a trial-level model with item fixed effects and participant-clustered standard errors
gives $-21.1$ $[-38.1, -4.2]$, $p = .015$; and a condition-label randomization test with 20,000
permutations gives $p = .014$. The same battery applied to Standard AI against Human advisor
returns $-12.7$ $[-29.4, 4.0]$, $p = .134$ to $.145$, and to the two AI framings against one
another $-8.4$ $[-24.8, 8.0]$, $p = .30$ to $.32$. Moderation of the pairwise contrast by loss
aversion was $+0.9$ points per standard deviation $[-14.9, 16.7]$, $p = .91$.
\paragraph{Individual differences and out-of-sample prediction.}
At the participant level, loss aversion correlated $r = -.073$ $[-.164, .019]$ with the individual
direction contrast. In ten-fold cross-validation repeated over twenty shuffles, source and task
version predict individual recommendation effects with an out-of-sample $R^{2}$ of $4.2\%$; adding both
risk indices leaves it at $4.3\%$. The change is less than one tenth of a percentage point and does
not constitute a meaningful gain in prediction.
\paragraph{Analytic-choice variants.}
Table~\ref{tab:analytic-variants} reports a parallel frequentist logistic family used to make the
main-text robustness statement directly checkable. These models predict trial-level agreement,
include item fixed effects and a participant random intercept, and use Standard AI as the source
reference. The Rule-disclosed AI interaction remains above one and the Human advisor interaction
below one under every trial-level variant. The participant-aggregated model uses one binomial count
per participant and direction, with participant-clustered standard errors; its omnibus interaction
test remains reliable. Since the manuscript's coherent Bayesian primary model omits the risk
covariate, the ``no risk covariate'' row is the frequentist analogue closest to that primary
specification rather than a change to the Bayesian primary model.
\begin{table*}[t]
\caption{Source-by-recommendation-direction robustness variants. Entries for Rule-disclosed AI and Human advisor are interaction odds ratios relative to Standard AI, with 95\% confidence intervals. The omnibus column tests all source-by-direction interactions jointly.}
\label{tab:analytic-variants}
\centering
\small
\begin{tabularx}{\textwidth}{@{}>{\raggedright\arraybackslash}X r r r r r@{}}
\toprule
\textbf{Specification} & \textbf{Participants} & \textbf{Trials/cells} & \textbf{Rule AI $\times$ direction} & \textbf{Human $\times$ direction} & \textbf{Omnibus $p$} \\
\midrule
Trial-level, risk adjusted & 455 & 5,460 & $1.44$ $[1.06,1.96]$ & $0.59$ $[0.43,0.79]$ & $<.001$ \\
Adds mirrored-version fixed effect & 455 & 5,460 & $1.44$ $[1.06,1.96]$ & $0.59$ $[0.43,0.79]$ & $<.001$ \\
Strict payment/IP sample & 448 & 5,376 & $1.38$ $[1.01,1.89]$ & $0.58$ $[0.43,0.78]$ & $<.001$ \\
No risk-preference covariate & 455 & 5,460 & $1.44$ $[1.06,1.96]$ & $0.59$ $[0.43,0.79]$ & $<.001$ \\
Excludes disclosure-check failures & 449 & 5,388 & $1.51$ $[1.10,2.07]$ & $0.59$ $[0.43,0.79]$ & $<.001$ \\
Participant-level aggregation & 455 & 910 & $1.46$ $[0.72,2.99]$ & $0.59$ $[0.29,1.18]$ & $.034$ \\
\bottomrule
\end{tabularx}
\end{table*}
The Rule-disclosed AI minus Human recommendation-effect difference was also stable across the
already fitted Bayesian specifications: $+4.31$ points $[-2.53,10.91]$ under the primary model,
$+4.83$ $[-2.63,12.57]$ in the risk-adjusted sensitivity, and $+3.69$ $[-3.96,11.08]$ under the
raw Option-B recoding. None established equivalence within the primary five-point margin.
\paragraph{Odds ratios and the raw-option specification check.}
Direction-effect odds ratios were $2.13$ $[1.75, 2.60]$ for Standard AI, $2.46$ $[1.98, 3.04]$ for
Rule-disclosed AI, $1.97$ $[1.61, 2.42]$ for Human advisor and $1.19$ $[0.97, 1.45]$ for Random
peer. Recoding every choice by raw option label and crossing source with the randomized A/B
recommendation, indicating Option B rather than Option A shifted Option-B choice by $+17.5$
$[12.6, 22.5]$ points under Standard AI, $+21.0$ $[15.5, 26.5]$ under Rule-disclosed AI, $+17.3$
$[11.9, 22.8]$ under Human advisor, and $+3.8$ $[-1.6, 9.0]$ under Random peer.
\paragraph{Item-level consistency.}
All 12 lotteries showed a positive recommendation effect whose interval excluded zero, pooled estimate
$+15.7$ points, item-level estimates ranging from $+9.4$ to $+25.8$ points, with no detectable
heterogeneity across items, $Q(11) = 15.45$, $p = .163$. Standard AI and Rule-disclosed AI each
exceeded Random peer on 11 of 12 items (sign-test $p=.006$ for each), Human advisor did so on 10 of
12 ($p=.039$), and Standard AI exceeded Human advisor on 7 of 12 ($p=.77$).
\paragraph{Trial position.} To test whether the influence of Rule-disclosed AI weakened over the task, we added centered trial position to the primary model and estimated how the recommendation effect changed across the 12 trials. We found no evidence of decline. The Rule-disclosed AI recommendation effect changed by $-0.1$ percentage points per trial $[-1.6, 1.4]$, and was $21.3$ points in the first six trials and $20.6$ in the last six, a difference of $-0.7$ $[-10.9, 9.5]$. Its trajectory did not differ detectably from that of Standard AI: the difference in slopes (Rule-disclosed AI minus Standard AI) was $+0.1$ points per trial $[-1.9, 2.1]$. Choices in the \emph{No advice} condition showed no detectable drift across trials ($+0.1$ points per trial $[-0.5, 0.7]$). The lower end of the 90\% interval, the bound used by the two one-sided tests, rules out a decline steeper than about 1.3 points per trial, which would remove roughly two-thirds of the effect by the final trial. The estimates are not precise enough to establish that any decline was smaller than the margin used for our other equivalence tests, one quarter of the effect across the task ($\pm 0.44$ points per trial; two one-sided tests, $p = .33$). We therefore report that we detected no weakening, not that influence was constant. Results were unchanged with the mirrored task version as a fixed effect, in the stricter sample, under the raw Option A/Option B coding, when excluding participants at floor or ceiling, and with trial position entered as a 12-level factor.

\paragraph{Post-task source evaluations.}
Table~\ref{tab:posttask-source-evaluations} gives the descriptive quantities underlying the
post-task comparisons in the Results. The proportional-odds model of perceived influence gave odds
ratios against Random peer of $3.12$ $[1.93,5.07]$ for Standard AI, $2.38$ $[1.45,3.90]$ for
Rule-disclosed AI, and $2.14$ $[1.30,3.54]$ for Human advisor. The three pairwise comparisons among
expert framings were $1.32$ $[0.84,2.08]$, $1.43$ $[0.91,2.26]$, and $1.12$ $[0.70,1.81]$; all
included one. Binary logistic comparisons against Random peer yielded odds ratios of $0.53$
$[0.31,0.89]$, $0.47$ $[0.27,0.81]$, and $0.60$ $[0.34,1.03]$ for selecting ``not helpful'';
$1.54$ $[0.90,2.61]$, $2.09$ $[1.20,3.62]$, and $1.63$ $[0.94,2.85]$ for ``reliable''; and
$2.08$ $[0.91,4.76]$, $1.51$ $[0.62,3.69]$, and $1.13$ $[0.44,2.91]$ for ``confident,'' in the
order Standard AI, Rule-disclosed AI, Human advisor.
\begin{table}[t]
\caption{Post-task source evaluations by randomized source framing. Influence is scored 0--6; the remaining columns are percentages.}
\label{tab:posttask-source-evaluations}
\scriptsize
\centering
\setlength{\tabcolsep}{3pt}
\begin{tabularx}{\linewidth}{@{}>{\raggedright\arraybackslash}X r r r r r r@{}}
\toprule
\textbf{Source} & \textbf{$n$} & \textbf{Mean influence} & \textbf{Any influence} & \textbf{Not helpful} & \textbf{Reliable} & \textbf{Confident} \\
\midrule
Standard AI & 132 & 1.96 & 68.2 & 49.2 & 42.4 & 15.9 \\
Rule-disclosed AI & 108 & 1.63 & 68.5 & 46.3 & 50.0 & 12.0 \\
Human advisor & 107 & 1.59 & 62.6 & 52.3 & 43.9 & 9.3 \\
Random peer & 108 & 1.00 & 42.6 & 64.8 & 32.4 & 8.3 \\
\bottomrule
\end{tabularx}
\end{table}
\paragraph{Reproducibility.}
The companion analysis materials retain the primary fitted model and posterior draws, the
draw-level estimand derivation, the participant-level robustness routines, and the dedicated
Rule-disclosed AI versus Human advisor equivalence script. The latter writes the Bayesian summary,
ROPE sensitivity, participant-level TOST, version-adjusted regression, coding audit, model
diagnostics, and session information as separate machine-readable outputs.
\clearpage
\section{Preregistration and Changes to the Study Plan}
\label{app:preregistration}
An initial plan was preregistered (\href{https://osf.io/8sz96/}{OSF registration 8sz96}). Before data collection, we changed recommendation direction from a between-participant factor to six safer and six riskier recommendations per participant, enabling within-participant estimation of recommendation effects. Budget constraints reduced planned recruitment (565 analyzed versus 1,064 registered). Before data collection, we selected a Bayesian hierarchical approach because it better suited the revised study design. These decisions were not reflected in the registration. The reported model replaces the registered GEE, with risk adjustment examined in sensitivity analysis. Payment- and disclosure-comprehension restrictions were also examined in sensitivity analyses rather than applied to primary inclusion. The equivalence comparisons and margins differed from those registered (Appendix~\ref{app:primary-equivalence}). The 100-participant reversed-position follow-up was not preregistered. The registration also listed trial-level confidence ratings and a post-task measure of felt responsibility; these were not included in the final survey. Response times were recorded but were not analyzed.

The between-source directional-profile comparisons, including Rule-disclosed AI versus Human advisor, were not preregistered. The trial-position analysis was added in response to reviewer feedback and was also not preregistered.

\paragraph{Registered hypotheses.} Table~\ref{tab:analysis-status} maps the registered hypotheses onto the reported analyses. The registered confirmatory family (H1a, H1b, H3a, H3b, and H4) was specified for a design in which recommendation direction varied between participants and was analyzed with GEE logistic regression. After the change to a within-participant design, made before data collection, we estimated the corresponding quantities with the Bayesian model.

\begin{table}[ht]
\small
\caption{Registered hypotheses and the corresponding reported analyses.}
\label{tab:analysis-status}
\begin{tabular}{p{0.20\linewidth}p{0.36\linewidth}p{0.36\linewidth}}
\toprule
Registered hypothesis & Reported analysis & Note \\
\midrule
H1a, H1b & Standard AI shifts relative to \emph{No advice}, by direction (Table~\ref{tab:control-benchmark}) & Re-estimated under the within-participant design and Bayesian model \\
H3a & $D$: Standard AI versus Random peer & Registered as compliance pooled over direction, which is a rescaling of $D$ \\
H3b & $D$: Standard AI versus Human advisor & Reported as the interaction odds ratio, 1.08 $[0.81, 1.44]$ (95\% credible interval; Section~\ref{sec:results-influence}); practical equivalence was not established \\
H4 & $D$: Rule-disclosed AI versus Standard AI & The predicted attenuation was not observed \\
H2 (secondary) & Moderation of the recommendation effect by participants' post-task risk-preference measures (Section~\ref{sec:results-selective}); item-level estimates (Appendix~\ref{app:robustness}) & Examined at the participant level rather than the item level: neither risk-preference index moderated the recommendation effect, and the effect did not vary detectably across the 12 lottery pairs \\
GEE model & Bayesian hierarchical primary model & Chosen before data collection \\
\bottomrule
\end{tabular}
\end{table}
\end{document}